\documentclass[a4paper,fleqn]{cas-sc}

\usepackage[authoryear,longnamesfirst]{natbib}
\usepackage{caption}
\usepackage{subcaption}
\usepackage{graphicx}
\usepackage{makecell}
\usepackage{tabularx}
\usepackage{placeins}
\usepackage{afterpage}
\usepackage{amsmath,amssymb}
\usepackage{float}
\usepackage{longtable} 
\usepackage{booktabs} 
\usepackage{array}

\usepackage{algorithm} 
\usepackage{algpseudocode}

\def\tsc#1{\csdef{#1}{\textsc{\lowercase{#1}}\xspace}}
\tsc{WGM}
\tsc{QE}

\begin{document}
\let\WriteBookmarks\relax
\def\floatpagepagefraction{1}
\def\textpagefraction{.001}

\shorttitle{Co-Optimizing Storage, Electrolyzer, and Grid Expansion at Nodal Resolution: Implications for German Transmission Planning}    

\shortauthors{Grübler, Klein and Müsgens}  

\title [mode = title]{Co-Optimizing Storage, Electrolyzer, and Grid Expansion at Nodal Resolution: Implications for German Transmission Planning}  

\tnotemark[1] 
\tnotetext[1]{Lene Marie Grübler's and Felix Müsgens's research is supported by the German Federal Government, the Federal Ministry of Research, Technology and Space and the State of Brandenburg within the framework of the joint project EIZ: Energy Innovation Center (project numbers 85056897 and 03SF0693A) with funds from the Structural Development Act (Strukturstärkungsgesetz) for coal-mining regions. Felix Müsgens gratefully acknowledges financial support from the Federal Ministry of Education and Research of Germany in the Ariadne project (03SFK5S0).} 

\author[1, 2]{Lene Marie Grübler}
\cormark[1]
\cortext[1]{Corresponding author}
\ead{grueblen@b-tu.de}
\credit{Conceptualization of this study, Methodology, Software, Data curation, Writing - Original draft preparation, Visualization}
\affiliation[1]{organization={50Hertz Transmission GmbH},
            addressline={Heidestraße 2},
            city={Berlin},
            postcode={10557},
            country={Germany}}

\author[1]{Martin Klein}
\cormark[1]
\credit{Conceptualization of this study, Methodology, Software, Writing - review \& editing}

\author[2]{Felix Müsgens}
\credit{Supervision, Writing - review \& editing}
\affiliation[2]{organization={Brandenburg University of Technology},
            addressline={Siemens-Halske-Ring 13}, 
            city={Cottbus},
            postcode={03044}, 
            country={Germany}}

\begin{abstract}
The transition to a renewable energy system requires technologies that provide flexibility across time and space. This study quantifies how battery storage systems and electrolyzers affect transmission expansion requirements and system operation in Germany in 2040 by distinguishing the effects of optimizing their dispatch, siting, and capacity expansion at nodal resolution. We apply a two-step modeling approach combining a European zonal capacity expansion problem with an hourly, nodal capacity expansion problem of the German energy system. A stabilized Benders decomposition enables the efficient solution of the resulting large-scale optimization problem. Compared with optimizing transmission expansion alone, additionally optimizing battery or electrolyzer expansion reduces annualized AC line investment cost by 10\% and 8\%. Their joint optimization reduces AC line investment costs by 18\%. Battery expansion primarily relieves east--west transmission corridors, whereas electrolyzers located near northern wind generation reduce north--south transmission requirements. The results show that batteries and electrolyzers reduce transmission investment through complementary temporal and spatial flexibility, with the largest benefits arising from their coordinated planning.
\end{abstract}

\begin{highlights}
\item Joint optimization of transmission, storage and electrolyzer operation and expansion at nodal resolution. 
\item Full benefits of co-planning are only leveraged if not only operation but also expansion is optimized jointly. 
\item Co-planning of transmission expansion together with storage and electrolyzer expansion can reduce transmission line expansion cost by up to 18 \%. 
\end{highlights}


\maketitle

\section{Introduction}\label{sec:intro}
The German energy transition is expected to substantially increase electricity demand through the direct electrification of final energy uses and the indirect electrification of sectors relying on hydrogen and other electricity-based fuels. Meeting this demand requires a substantial expansion of renewable electricity generation. The intermittent and spatially concentrated availability of these resources increases the need for flexibility both over time and across geographically distinct locations. Such flexibility can be provided through transmission infrastructure, energy storage, and spatially and temporally flexible electricity demand.

Battery storage systems can provide temporal flexibility by shifting electricity between periods of surplus generation and high demand. Their modularity and flexible siting additionally allow capacity to be located at different locations in the transmission network, where they can alleviate local congestion. Electrolyzers can provide a complementary form of flexibility by converting electricity into hydrogen and shifting electricity consumption toward periods and locations with high renewable availability. Both technologies can therefore reduce peak transmission flows and potentially substitute for parts of the required grid expansion. The extent to which these technologies relieve transmission congestion depends not only on how they are operated, but also on their location and installed capacity.

Reducing transmission requirements through battery storage systems and electrolyzers requires investment in these technologies, creating trade-offs among the different flexibility options. Because their system functions may be complementary or substitutive, their expansion and operation should ideally be optimized jointly to exploit potential cost savings. This coordination is particularly relevant for transmission expansion planning, which is characterized by high capital costs and long planning horizons. The early identification of cost-efficient development pathways is therefore essential. 

Previous studies have examined trade-offs between transmission expansion and storage investment, with several finding that storage systems can partially substitute for transmission infrastructure \cite{bustos2018,gan2019,Wu2023,Moradi-Sepahvand2023}. However, these analyses generally consider stylized or comparably small power systems and, in some cases, use a reduced temporal resolution. Sector-coupled studies additionally demonstrate the potential contribution of flexible hydrogen production but do not systematically distinguish how electrolyzer and battery flexibility individually affect transmission expansion requirements (\cite{longoria2021,gils2021,Lindner2025}). Studies combining hourly resolution with a broad sectoral scope also tend to rely on spatially aggregated system representations (\cite{gils2021,Lindner2025}).

Quantifying transmission expansion requirements, however, requires a spatially detailed, preferably nodal, representation of the transmission grid to determine expansion requirements correctly (\cite{Horsch2017}). At the same time, accurately representing the flexibility of storage systems and electrolyzers in renewable dominated energy systems requires a high temporal resolution to capture fluctuations in generation patterns (\cite{Goeke2022}). As none of the presented studies cover both, i.e. high spatial and high temporal resolution, previous findings cannot be transferred directly to large-scale densely interconnected renewable energy systems as they exist in Europe. 

Existing literature therefore lacks a systematic assessment of whether, and to what extent, the joint optimization of battery storage systems, electrolyzers, and transmission infrastructure can reduce grid expansion requirements in large-scale energy systems. Furthermore, it remains unclear whether the benefits of battery storage systems and electrolyzers arise primarily from flexible operation or from optimized siting (of fixed capacity) and capacity additions.

Germany provides a particularly relevant case for addressing this research gap. Renewable generation and electricity demand are distributed unevenly across the country, creating substantial internal transmission requirements and other flexibility options. We therefore investigate how transmission expansion requirements in Germany change when the dispatch, spatial allocation, and capacity expansion of battery storage systems and electrolyzers are progressively optimized within a nodal energy system model. By introducing these optimization options sequentially, we distinguish between the effects of flexible nodal dispatch, spatial reallocation, and joint capacity expansion. 

Our study makes three main contributions: 
\begin{itemize} 
    \item We systematically quantify how jointly optimizing the dispatch, siting, and capacity expansion of battery storage systems and electrolyzers affect transmission expansion requirements in Germany.
    \item We provide policy-relevant evidence on whether optimized dispatch, siting, or capacity additions of battery storage systems and electrolyzers yields the largest reductions in grid expansion requirements and related costs. This distinction is important for the timely planning and coordination of energy system development pathways. 
\end{itemize}

Our analysis is based on an open-source representation of the German energy system with nodal spatial detail and hourly temporal resolution for the target year 2040. To account for Germany's central position within the European energy system while keeping the computational requirements manageable, we employ a two-step modeling approach. First, we solve a European zonal capacity expansion problem to determine cost-optimal installed capacities, dispatch, and cross-border electricity exchanges at hourly resolution. Second, selected results of the European optimization provide inputs to a nodal optimization of the German energy system, which determines transmission expansion requirements while accounting for Germany's internal transmission constraints. To solve the resulting large-scale German capacity expansion problem efficiently, we apply a stabilized Benders decomposition. 

Starting from a reference scenario in which only transmission expansion is optimized, we progressively allow the dispatch, siting, and total capacity of battery storage systems and electrolyzers to be determined within the German nodal model. This scenario sequence distinguishes reductions in transmission expansion requirements arising from operational flexibility, spatial allocation, and additional capacity expansion. We evaluate both technologies individually before optimizing them jointly to identify substitution and complementarity effects.

The remainder of this article is organized as follows. Section~\ref{sec:literature} reviews the related literature on multi-technology capacity expansion planning. Section~\ref{sec:methodology} summarizes the preparation of the input data, the two-step modeling approach and the scenario design. Furthermore, it introduces the modeling framework, including the mathematical formulation of the optimization problem and the stabilized Benders decomposition used to solve it. Section~\ref{sec:results} presents the results of the European capacity expansion problem and the scenario analysis. Finally, Section~\ref{sec:conclusion} summarizes the main conclusions and discusses their implications.

\section{Literature}\label{sec:literature}
Previous studies have co-optimized the expansion and operation of transmission infrastructure, generation, storage, and sector-coupling technologies. The related literature can be divided into two strands: transmission and storage co-planning and extensions that include hydrogen technologies. We compare these studies with respect to their technology scope, spatial and temporal resolution, treatment of investment and operational decisions, and findings on the interactions among transmission grids, storage systems, and hydrogen technologies. 

\cite{bustos2018} ask whether energy storage and transmission systems are substitutes or complements when jointly planned under increasing shares of renewable energy. They formulate an MILP storage and transmission expansion planning problem for a 27-bus representation of the Chilean electricity grid at reduced temporal resolution. Their central finding is that the relationship between storage and transmission technologies is system-dependent: in regions where renewable generation is spatially concentrated, storage systems can defer transmission investments, while in regions with well-distributed renewables storage systems complement rather than replace new lines.  \cite{gan2019} address the question of how transmission and storage can be co-planned under security constraints in energy systems with high wind penetration. Their problem is a security-constrained MILP, which they apply on the 53-bus Gansu energy system in China resolved at nodal level and with hourly operational time steps. Optimized storage dispatch together with redispatch of wind energy reduces newly built transmission lines. \cite{Wu2023} extend co-planning to hybrid AC/DC transmission networks with battery storage systems under renewable uncertainty. Case studies on a Garver 6-bus system and a provincial Jiangxi system with 44 buses and representative operating conditions show that storage can smooth power flows and defer line investments, especially under high renewable uncertainty. \cite{Moradi-Sepahvand2023} investigate multi-stage storage, transmission, and generation expansion planning under renewable targets. Spatially, they perform their analysis on the IEEE RTS 24-bus and IEEE 118-bus systems; temporally, they aggregate hours via a chronological time-period clustering algorithm. They show that co-planned batteries and the bundling of existing lines together defer both greenfield transmission investments and renewable curtailment. 
\cite{yamujala2025} broaden the perspective to a sector-coupled multi-country setting around the Baltic and North Sea, using the open-source Balmorel model with country-level spatial resolution and hourly temporal resolution towards 2050. They analyze different scenarios in which they apply restrictions on transmission expansion, vary storage costs and assume different sector coupling levels resulting in different hydrogen demands. They show that transmission is part of the least-cost pathway at all sector coupling levels, while storage becomes increasingly important as sector coupling deepens. 

\cite{longoria2021} co-optimize generation, electrical storage, electrolyzer expansion, and reinforcement of existing transmission assets under 2030 policy targets for the Irish energy system, using a nodal grid representation with hourly operational resolution. Their results indicate no complementarity between electrolyzer expansion and transmission reinforcement. Instead, lower reinforcement requirements arise in the renewable-target scenarios because spatially distributed renewable generation and storage investments partially substitute for reinforcement of congested transmission corridors. \cite{gils2021} ask what the cost-optimal design of sector coupling looks like on the pathway to a climate-neutral German energy system in 2050. Using the REMix framework at hourly resolution and with an aggregated spatial representation of Germany, they jointly optimize capacities and dispatch of all major electricity, heat, transport, and gas technologies. Regarding the interplay with grid and storage they show that flexible hydrogen production via electrolysis plays a dominant role but does not displace other flexibility options, and that a hydrogen transport network together with underground storage is part of the least-cost system. \cite{Lindner2025} address whether integrated cross-sectoral planning can reduce costs compared with existing national plans for Germany. Their open-source PyPSA-DE model resolves the German electricity and hydrogen transmission networks, together with neighboring countries, at approximately 30 German nodes and hourly resolution, in 5-year myopic steps from 2020 to 2045. Compared to the national grid development plan they report approximately one third lower electricity transmission expansion, mainly attributable to integrated planning across sectors, regional prices, and system-optimal offshore wind use. Although PyPSA-DE combines hourly resolution with a regional representation of Germany, its approximately 30 German nodes do not permit the detailed identification of bottlenecks within the transmission network considered in our analysis.

In summary, existing studies establish that storage systems can either complement or partially substitute for transmission expansion, depending on the spatial distribution of renewable generation, technology costs, and modeled operational constraints. However, studies with detailed nodal network representations are generally applied to test systems or comparatively small real networks, sometimes using representative operating periods rather than a full chronological year. Conversely, studies with full-year hourly resolution and broad sectoral scope generally employ spatially aggregated representations. Recent sector-coupled studies for Germany capture interactions among electricity, hydrogen, storage, and transmission infrastructure, but do not isolate the individual contributions of flexible dispatch, spatial allocation, and additional battery and electrolyzer capacity to reductions in transmission expansion requirements.

To the best of our knowledge, no previous study has systematically distinguished how flexible dispatch, optimized siting, and additional capacity expansion of battery storage systems and electrolyzers affect transmission expansion requirements using an hourly model with a detailed nodal representation of the transmission grid. We address this gap by solving an hourly, nodal capacity expansion problem for Germany embedded in a broader European zonal context. Our structured scenario design separates reductions in transmission expansion requirements arising from flexible dispatch, optimized siting, and additional capacity expansion of battery storage systems and electrolyzers.

\section{Methodology and Data}\label{sec:methodology}

Our analysis focuses on the extent to which flexible dispatch, siting (of constant capacity), and capacity expansion of battery storage systems and electrolyzers can reduce transmission expansion requirements. We analyze the trade-offs between these three flexibility options for a given generation portfolio that meets Germany's projected electricity demand and the country's renewable generation capacity targets for the target year 2040. Because Germany is integrated into the interconnected European power system, electricity exchanges with neighboring countries must be considered when assessing national transmission expansion requirements. To derive realistic cross‑border power flows and generation capacity levels, we adopt a two‑step modeling approach. 

First, we solve a European zonal capacity expansion problem to determine installed generation, storage, and electrolyzer capacities, as well as hourly dispatch and cross-border electricity exchanges. In the European zonal model, the transmission network is represented at the bidding-zone level and internal transmission constraints within bidding zones are neglected. As one bidding zone comprises all of Germany, this problem formulation thus abstracts from inner-German transmission constraints. We hereafter refer to this problem as \textit{European zonal model}. Second, we perform a scenario analysis on a nodal problem of the German energy system. The key difference in the nodal problem is that inner-German power flows are modeled in high spatial resolution, and that the problem optimizes expansion of the German transmission grid in all scenarios. Furthermore, we explore additional degrees of freedom for the dispatch, siting, and capacity expansion of battery storage systems and electrolyzers, replacing the results from the European zonal model with results from the nodal problem. We hereafter refer to this representation as \textit{German nodal model}. 

The general problem formulation of the European zonal and German nodal model are identical. The key difference is spatial resolution, which also requires additional equations in the German nodal model.

The European zonal and the German nodal model are linked in two ways. First, the cross-border electricity exchanges obtained from the European optimization are considered as additional load or injection at the German border nodes, i.e. they are an input parameter in the German nodal model.\footnote{To avoid grid expansion in Germany being caused by otherwise not realizable electricity exchanges with the neighboring bidding zones, we allow these cross-border exchanges to be adjusted at a cost in the nodal model.} Second, the European zonal model optimizes total capacities of generation (both conventional and renewable technologies), storage, and electrolyzer technologies for the German bidding zone as well as dispatch time series for all these technologies. In all scenarios, the German nodal model uses the European model's investment decisions on generation capacity (both conventional and renewable technologies) as input parameters. Scenarios vary with respect to the final optimization of investment and dispatch of batteries and electrolyzers, increasing the flexibility between scenarios. 

\begin{figure}[pos=H]
\centering 
\includegraphics[width=0.7\linewidth]{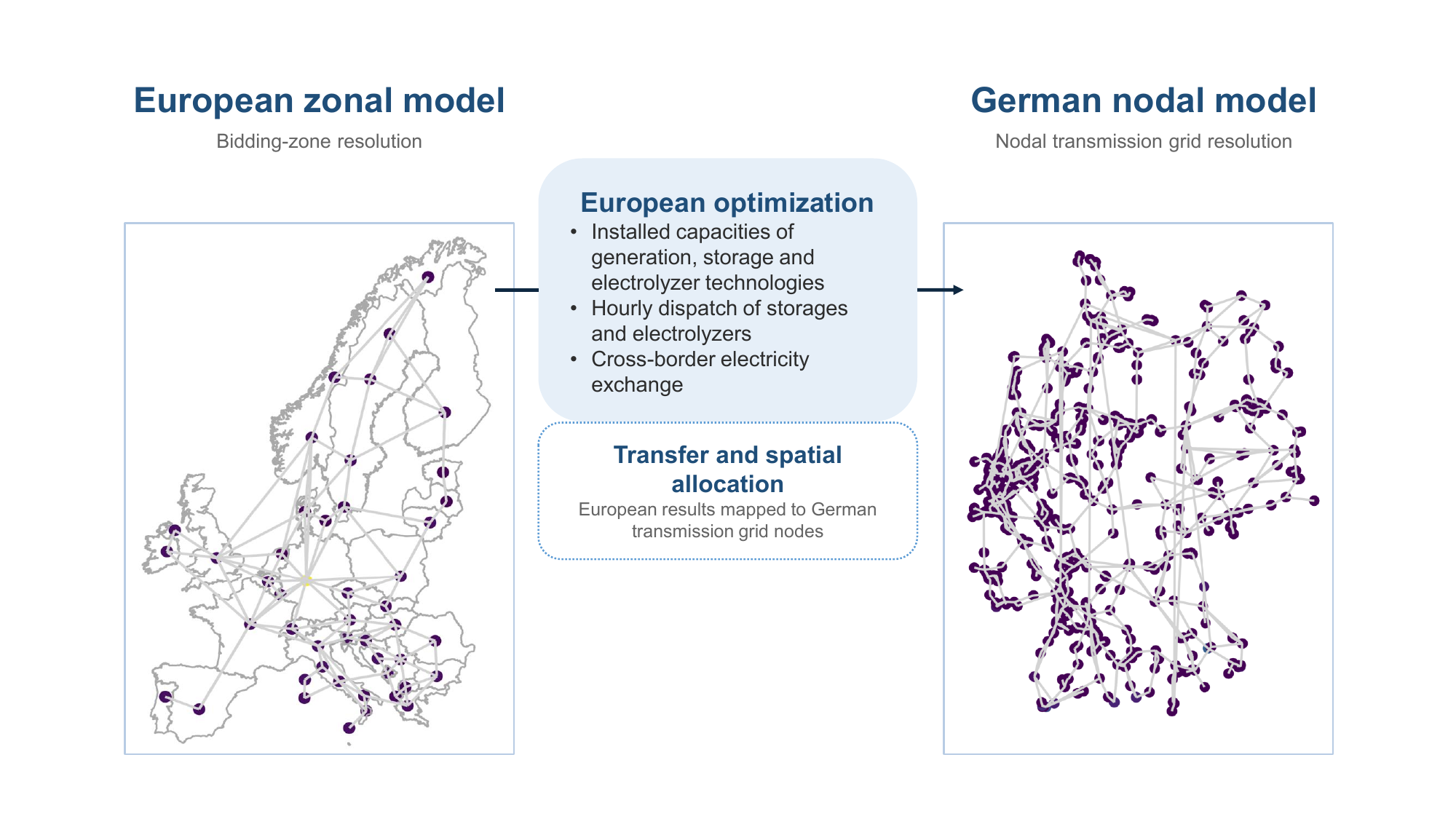}
\caption{Illustration of two-step modelling process}
\label{fig:visu_modeling_process}
\end{figure}

The two-step approach is illustrated in Figure \ref{fig:visu_modeling_process}.
The following subsections describe the preparation of input data, subsection \ref{subsec:data}, as well as the modeling assumptions of the European zonal and German nodal models, cf. subsections \ref{subsec:method_eur_model} and \ref{subsec:method_german_model}. In subsections \ref{subsec:model_formulation} and \ref{subsec:benders_decomp} we provide the formulation of the optimization problem we solve and a description of the stabilized Benders decomposition algorithm we use to solve the problem. 

\subsection{Data}\label{subsec:data}
Implementing the two-step modeling approach requires two complementary input datasets: a European dataset with a spatially aggregated representation of the relevant energy system components and a detailed nodal dataset covering the German transmission grid and its connected assets. The following briefly summarizes the data processing steps, while a detailed description is provided in \ref{appendix_data_prep}. 

Both input data sets are defined based on openly available data prepared via the PyPSA-eur framework, v2025.07.0, with targeted adjustments to provide consistent inputs for the European zonal and German nodal representations (\cite{Brown_PyPSA-Eur}).
For Germany, the transmission grid representation is based on data from open street map (OSM), which preserves multiple voltage levels and includes AC lines, DC lines, and power transformers, resulting in a detailed network with 794 buses. The network represents the expansion state of the German transmission grid in 2025. To this we add selected large-scale DC transmission projects introduced in previous Grid Development Plans of the German grid operators. Precisely, we only add the DC transmission projects, that have reached an advanced stage of planning. Adding these DC projects shall ensure model feasibility by introducing large transmission capacities in the north-south corridors, which are crucial to overcome the large distances between regions of high electricity demand and offshore wind generation in Germany. We do not include future AC transmission expansion projects because AC grid expansion is determined within the German nodal optimization. Transmission expansion is restricted to AC reinforcement along existing corridors. This assumption reflects the preference for reinforcing existing transmission corridors rather than constructing new corridors. 

Existing generation capacities, renewable potentials, and electricity demand time series from PyPSA-eur are mapped to this OSM-based network. Future electricity and hydrogen demand as well as future generation, storage, and electrolyzer capacities are not included in the PyPSA-eur data set. Future electricity and hydrogen demand are therefore derived from the National Trends scenario of the Ten-Year-Network-Development-Plan (TYNDP) 2024, published by the European gas and electricity network operators (\cite{entsoe2024}). For simplicity, the PyPSA-eur electricity demand time series are simply upscaled to the projected 2040 demand levels of the TYNDP scenario. Generation, storage and electrolyzer capacities for Germany and the remaining European countries are optimized with the European zonal optimization. Because this study focuses on the electricity sector, we do not model the hydrogen sector or hydrogen network expansion in detail. Nevertheless, we account for the electricity demand associated with hydrogen production. For this purpose, we use the electrolyzer operation profiles provided in the results of the TYNDP National Trends scenario for 2040 and convert the resulting hydrogen production into hydrogen demand profiles. The treatment of these profiles in the European and German optimization problems is described in the following subsections.

\subsection{European zonal model}
\label{subsec:method_eur_model}
The European zonal capacity expansion model jointly optimizes technology capacities, hourly dispatch, and cross-border electricity exchanges, while imposing German renewable expansion targets for 2040. Electrolyzer operation is optimized flexibly while preserving the annual hydrogen demand.

The European zonal optimization only provides total capacities for the German bidding zone. These are subsequently transferred to the detailed nodal network. Renewable capacities are spatially allocated according to site-specific expansion potentials, whereas batteries and electrolyzers are distributed evenly across eligible buses when their siting is not optimized endogenously. As this study focuses on the electricity sector, we do not explicitly model the German hydrogen network, but assume that it will be sufficiently expanded to transport hydrogen across different regions. Hydrogen demand is therefore assigned to a single hydrogen node and can be served by any electrolyzer in the country.

European cross-border electricity exchanges are transferred to the German nodal model as reference profiles, thereby providing consistent boundary conditions for the subsequent detailed optimization of the German energy system.

\subsection{Scenario analysis with German nodal model}
\label{subsec:method_german_model}
Building on the results of the European optimization, we define a sequence of scenarios that progressively expands the set of decision variables optimized within the German nodal model. AC transmission expansion is optimized in all scenarios, while the scenario names indicate the additional flexibility decisions included in the respective scenario. They differ in whether the dispatch, spatial allocation, and total installed capacities of battery storage systems and electrolyzers are fixed based on the results of the European zonal optimization or re-optimized within the German nodal model. In all scenarios, the nodal model is solved at hourly resolution for the target year 2040.

The \textit{Grid Expansion} scenario serves as the reference scenario for all subsequent comparisons. AC transmission expansion is the only endogenous \textit{investment} decision in this scenario. The installed capacities and locations of renewable generators, storage systems, and electrolyzers are derived from the European optimization and remain fixed.

The dispatch profiles of battery storage systems and electrolyzers are also fixed at the profiles obtained from the European optimization. Their operational flexibility is therefore not available to reduce transmission congestion. Renewable generation follows the dispatch obtained from the European optimization but may be curtailed at no additional cost. By contrast, the dispatch of thermal generators is re-optimized within the German nodal model. Deviations from the dispatch obtained from the European optimization represent redispatch measures undertaken to relieve internal transmission congestion. Consequently, the solution of this scenario represents a post-redispatch system state in which transmission expansion, thermal dispatch, renewable curtailment, and physical power flows are jointly determined subject to the internal transmission constraints of the German grid. Hydro storage systems are also available for redispatch. However, their state of charge is reset at the end of every week to the corresponding level obtained from the European zonal optimization. This restriction reflects the assumption that redispatch can affect short-term hydro operation but does not substantially alter long-term storage cycles. Although large-scale battery storage systems may also participate in redispatch, battery dispatch is fixed in the Grid Expansion scenario. This assumption enables the contribution of battery flexibility to be isolated in the subsequent scenarios.

Cross-border electricity exchanges obtained from the European optimization serve as reference profiles in the German nodal model. To prevent transmission expansion within Germany from being driven by an inflexible representation of these exchanges, the German nodal optimization may reduce the magnitude of the reference exchange profiles. Such reductions are penalized in the objective function. To prioritize domestic redispatch over cross-border exchange reductions, the penalty for the latter is set approximately 10\% above the maximum cost of domestic redispatch. Specifically, the cost is based on electricity generation by the domestic power plant with the highest marginal cost, accounting for the round-trip efficiency of battery storage. To maintain feasibility under all modeled conditions, we additionally introduce feasibility slack variables in the nodal electricity balances and storage energy balances. These variables represent unserved electricity demand or surplus electricity that cannot be absorbed by the system. 

In the \textit{Battery Dispatch} scenario, transmission expansion and battery dispatch are optimized jointly, while the locations and installed capacities of battery storage systems remain fixed at the values derived from the European optimization. This scenario isolates the effect of short-term battery dispatch flexibility on transmission expansion requirements. The Battery Siting scenario additionally allows the capacity obtained from the European optimization to be reallocated among the eligible buses of the German nodal model, while total capacity is fixed at the level obtained from the European optimization. Because spatially resolved estimates of maximum installable battery capacity are unavailable, capacity at each eligible bus is limited to 1,000~MW. This nodal upper bound prevents an unrealistic concentration of battery capacity at individual buses and supports numerical stability. In the \textit{Battery Expansion} scenario, total German battery capacity is not anymore constrained to meet the optimized total capacity from the European optimization. Transmission expansion and the dispatch, siting, and capacity expansion of battery storage systems are therefore optimized jointly. Battery capacity remains limited to 1,000~MW at each eligible bus.

The \textit{Electrolyzer Dispatch} scenario evaluates how temporal flexibility in hydrogen production affects transmission expansion requirements. Because the analysis focuses on the electricity sector, we do not explicitly represent hydrogen transmission or storage infrastructure. Instead, all electrolyzers are connected to a single system-wide hydrogen bus. This representation assumes that the aggregated German hydrogen demand can be supplied by any electrolyzer, irrespective of its location within Germany. Given the uncertainty surrounding the temporal flexibility of future hydrogen demand, we allow electrolyzer dispatch to vary within weekly time windows while satisfying the prescribed weekly hydrogen demand. This formulation captures short-term temporal flexibility while preventing hydrogen production from being shifted across longer periods. The \textit{Electrolyzer Siting} scenario additionally allows electrolyzer capacity to be reallocated among the eligible buses of the German nodal model. Total electrolyzer capacity in Germany remains fixed at the level obtained from the European zonal optimization, while transmission expansion and electrolyzer dispatch and siting are optimized jointly. As spatially resolved estimates of maximum installable electrolyzer capacity are unavailable, electrolyzer capacity is limited to 1,000~MW at each eligible transmission grid node. Weekly hydrogen-demand constraints remain unchanged from the Electrolyzer Dispatch scenario. In the \textit{Electrolyzer Expansion} scenario, we remove the constraint restricting the total built out of electrolyzer capacity. Expansion is therefore only limited by the maximum built out of 1,000 MW per node. It should be noted that additional electrolyzer capacity does not increase total hydrogen production but provides greater temporal and spatial flexibility in meeting the prescribed hydrogen demand.

In the final \textit{Battery and Electrolyzer Expansion} scenario, transmission expansion and the dispatch and capacity expansion of battery storage systems and electrolyzers are optimized jointly. This scenario captures potential complementarities and substitution effects between the two flexibility technologies. The resulting reduction in transmission expansion requirements represents the maximum potential identified within the scenario framework and under the assumptions of centralized operation, unrestricted access to flexibility, and the specified nodal capacity bounds.

\begin{table}[pos=H] 
\centering 
\caption{Degrees of freedom in the flexibility optimization of the German scenario analysis} 
\label{tab:scenario_overview} 
\renewcommand{\arraystretch}{1.15} 
\setlength{\tabcolsep}{4pt} 

\begin{tabular}{lccccccc} 
\toprule 
\multirow{2}{*}{Scenario} & \multirow{2}{*}{\shortstack{Grid\\Expansion}} & \multicolumn{3}{c}{Battery storages} & \multicolumn{3}{c}{Electrolyzers} \\ 
\cmidrule(lr){3-5} \cmidrule(lr){6-8} 
 &  & Dispatch & Siting & Expansion & Dispatch & Siting & Expansion \\ 
\midrule Grid Expansion & $\checkmark$ & -- & -- & -- & -- & -- & -- \\ 
Battery Dispatch & $\checkmark$ & $\checkmark$ & -- & -- & -- & -- & -- \\ 
Battery Siting & $\checkmark$ & $\checkmark$ & $\checkmark$ & -- & -- & -- & -- \\ 
Battery Expansion & $\checkmark$ & $\checkmark$ & $\checkmark$ & $\checkmark$ & -- & -- & -- \\ 
Electrolyzer Dispatch & $\checkmark$ & -- & -- & -- & $\checkmark$ & -- & -- \\
Electrolyzer Siting & $\checkmark$ & -- & -- & -- & $\checkmark$ & $\checkmark$ & -- \\ 
Electrolyzer Expansion & $\checkmark$ & -- & -- & -- & $\checkmark$ & $\checkmark$ & $\checkmark$ \\ 
Battery and Electrolyzer Expansion & $\checkmark$ & $\checkmark$ & $\checkmark$ & $\checkmark$ & $\checkmark$ & $\checkmark$ & $\checkmark$ \\ \bottomrule 
\end{tabular} 
\par\medskip
\begin{minipage}{\textwidth} 
\footnotesize \textit{Note:} A checkmark indicates that the corresponding decision is optimized within the German nodal model. A dash indicates that the decision is fixed based on the results of the European zonal optimization or the predefined spatial allocation. In the Siting scenarios, total installed capacity remains fixed, whereas both siting and total installed capacity are optimized in the Expansion scenarios.
\end{minipage} 
\end{table}

\subsection{Problem formulation}\label{subsec:model_formulation}
This subsection presents the mathematical formulation of the capacity expansion problem applied to the European zonal and the German nodal data set. For the German nodal analysis, scenario-specific restrictions determine which investment, siting, and dispatch decisions are fixed or optimized. The European zonal model is identical except for differences in its power flow optimization, its electrolyzer dispatch optimization period and the treatment of cross-border electricity exchanges. Differences between the nodal and zonal formulation are further described in the following. 

The capacity expansion problem is defined by Eqs.~\eqref{eq:objective_function}--\eqref{eq:domain_flow}. In the following notation, all model variables are capitalized, while parameters and coefficients are in lower case. The objective function of the model, as stated in Eq. ~\eqref{eq:objective_function}, minimizes total system costs. These comprise annualized investment costs, variable generation costs, costs for cross-border redispatch, and penalties associated with the use of feasibility slack variables.

\begin{table}[width=0.85\linewidth,cols=2,pos=htbp] 
\caption{Indices and sets} 
\label{tab:nomenclature_sets} 
\begin{tabular*}{\tblwidth}{@{}LL@{}} 
\toprule 
$a \in \mathcal{A}$ & Set of system assets, $\mathcal{A} = \mathcal{B} \cup \mathcal{G} \cup \mathcal{S} \cup \mathcal{E}$ \\ 
$a \in \mathcal{A}^{\mathrm{inv}}$ & Set of candidate assets for capacity expansion \\ 
$b \in \mathcal{B}$ & Set of transmission branches \\ 
$b \in \mathcal{B}^{c}$ & Set of pre-existing AC branches belonging to cycle $c$, $\mathcal{B}^{c} \subseteq \mathcal{B}^{AC}$ \\ 
$b \in \mathcal{B}^{AC}$ & Set of AC transmission branches \\ 
$b \in \mathcal{B}^{DC}$ & Set of DC transmission branches \\ 
$c \in \mathcal{C}$ & Set of independent cycles in the pre-existing AC network \\ 
$e \in \mathcal{E}$ & Set of electrolyzers \\ 
$g \in \mathcal{G}$ & Set of generation units, $\mathcal{G} = \mathcal{G}^{\mathrm{th}} \cup \mathcal{G}^{\mathrm{res}}$ \\ 
$g \in \mathcal{G}^{\mathrm{res}}$ & Set of renewable generation units \\ 
$g \in \mathcal{G}^{\mathrm{th}}$ & Set of thermal generation units \\ 
$n \in \mathcal{N}$ & Set of energy system nodes, $\mathcal{N} = \mathcal{N}^{\mathrm{el}} \cup \mathcal{N}^{\mathrm{hy}}$ \\ 
$n \in \mathcal{N}^{\mathrm{el}}$ & Set of electricity network nodes \\ 
$n \in \mathcal{N}^{\mathrm{hy}}$ & Set of hydrogen nodes \\ 
$n \in \mathcal{N}^{\mathrm{cb}}$ & Set of electricity network nodes connected to neighboring bidding zones, $\mathcal{N}^{\mathrm{cb}} \subseteq \mathcal{N}^{\mathrm{el}}$ \\ 
$s \in \mathcal{S}$ & Set of storage units, $\mathcal{S} = \mathcal{S}^{\mathrm{bat}} \cup \mathcal{S}^{\mathrm{hydro}}$ \\ 
$s \in \mathcal{S}^{\mathrm{bat}}$ & Set of battery storage systems \\ 
$s \in \mathcal{S}^{\mathrm{hydro}}$ & Set of hydro storage systems \\ 
$t \in \mathcal{T}$ & Set of time steps \\ 
$w \in \mathcal{W}$ & Set of weekly time windows \\ 
$\mathcal{T}_{w} \subseteq \mathcal{T}$ & Set of time steps belonging to week $w$ \\
$t^{\mathrm{end}}_{w}$ & Final time step of week $w$ \\
\bottomrule 
\end{tabular*} 
\end{table}

\begin{table}[width=0.85\linewidth,cols=2,pos=htbp] 
\caption{Variables} 
\label{tab:nomenclature_vars} 
\begin{tabular*}{\tblwidth}{@{}LL@{}} 
\toprule
$E_{s,t}$ & Energy level of storage unit $s$ at time step $t$ [MWh] \\ 
$F_{b,t}$ & Active power flow through transmission branch $b$ at time step $t$ [MW] \\ 
$CAP_{a}$ & Total available capacity of asset $a$ [MW] \\ 
$CH_{s,t}$ & Charging power of storage unit $s$ at time step $t$ [MW] \\ 
$CURT_{g,t}$ & Electricity curtailment of renewable generation unit $g$ at time step $t$ [MW] \\
$DCH_{s,t}$ & Discharging power of storage unit $s$ at time step $t$ [MW] \\ 
$EL_{e,t}$ & Electricity consumption of electrolyzer $e$ at time step $t$ [MW] \\ 
$GEN_{g,t}$ & Electricity generation of generation unit $g$ at time step $t$ [MW] \\ 
$INV_{a}$ & Additional capacity installed for candidate asset $a$ [MW] \\ 
$SPILL_{s,t}$ & Spillage from storage unit $s$ at time step $t$ [MW] \\ 
$RD^{\mathrm{cb}}_{n,t}$ & \makecell[l]{Reduction in the absolute cross-border electricity exchange\\at border node $n$ and time step $t$ [MW]}\\ 
$SLACK^{\mathrm{node},+}_{n,t}$ & Loss of load at node $n$ and time step $t$ [MW] \\ 
$SLACK^{\mathrm{node},-}_{n,t}$ & Dump energy at node $n$ and time step $t$ [MW] \\ 
$SLACK^{\mathrm{sto},+}_{s,t}$ & Virtual inflow into storage $s$ and time step $t$ [MW] \\ 
$SLACK^{\mathrm{sto},-}_{s,t}$ & Virtual spillage from storage $s$ and time step $t$ [MW] \\ 
\bottomrule 
\end{tabular*} 
\end{table}

\begin{table}[width=0.85\linewidth,cols=2,pos=htbp] 
\caption{Parameters} 
\label{tab:nomenclature_parameters} 
\begin{tabular*}{\tblwidth}{@{}LL@{}} 
\toprule 
$cb_{n,t}$ & Reference cross-border electricity exchange at border node $n$ and time step $t$ [MW] \\ 
$c^{\mathrm{inv}}_{a}$ & Annualized investment cost of asset $a$ [EUR/(MW\,a)] \\ 
$c^{\mathrm{op}}_{g}$ & Marginal operating cost of generation unit $g$ [EUR/MWh] \\ 
$c^{\mathrm{cb}}$ & Penalty cost of cross-border exchange reduction [EUR/MWh] \\ 
$c^{\mathrm{slack,node}}$ & Penalty cost of nodal energy balance feasibility slack [EUR/MWh] \\ 
$c^{\mathrm{slack,sto}}$ & Penalty cost of storage energy balance feasibility slack [EUR/MWh] \\ 
$cf_{g,t}$ & Availability factor of renewable generation unit $g$ at time step $t$ [$-$] \\ 
$d_{n,t}$ & Electricity demand at electricity node $n$ and time step $t$ [MW] \\ 
$e^{\mathrm{ref}}_{s,t}$ & Reference energy level of hydro storage unit $s$  at time step $t$ [MWh] \\ 
$\overline{e}_{s}$ & Maximum storage level relative to energy capacity of storage unit $s$ [$-$] \\ 
$\underline{e}_{s}$ & Minimum storage level relative to energy capacity of storage unit $s$ [$-$] \\ 
$ep_{s}$ & Energy-to-power ratio of storage unit $s$ [h] \\
$\eta^{\mathrm{el}}_{e}$ & Conversion efficiency of electrolyzer $e$ [$-$] \\ 
$\eta^{\mathrm{sto}}_{s}$ & Round-trip efficiency of storage unit $s$ [$-$] \\ 
$\gamma_{b,c}$ & Signed incidence of branch $b$ in independent cycle $c$, $\gamma_{b,c} \in \{-1,0,1\}$ \\ 
$h_{n,t}$ & Hydrogen demand associated with hydrogen node $n$ at time step $t$ [MWh] \\ 
$i_{s,t}$ & Natural inflow to storage unit $s$ at time step $t$ [MW] \\ 
$cap^{\mathrm{exist}}_{a}$ & Existing capacity of asset $a$ [MW] \\ 
$inv^{\mathrm{max}}_{a}$ & Maximum additional capacity of candidate asset $a$ [MW] \\ 
$gen^{\mathrm{ref}}_{g,t}$ & Reference electricity generation of renewable generation unit $g$ at time step $t$ [MW] \\ 
$\rho_{b}$ & Share of nominal transmission capacity of branch $b$ available for operation [$-$] \\ 
$\sigma^{\mathrm{cb}}_{n,t}$ & \makecell[l]{ Sign of the reference cross-border electricity exchange at border node $n$ and time step $t$;\\ $\sigma^{\mathrm{cb}}_{n,t} = \operatorname{sgn}\!\left(cb_{n,t}\right)$, with $+1$ for exports, $-1$ for imports, and $0$ for zero exchange [$-$] } \\
$\Delta t$ & Duration of one time step $t$ [h] \\ 
$x_{b}$ & Series reactance of AC transmission branch $b$ [$\Omega$] \\ 
\bottomrule 
\end{tabular*} 
\end{table}

\begin{equation}
\begin{aligned} 
\min \quad & \sum_{a \in \mathcal{A}^{\mathrm{inv}}} c^{\mathrm{inv}}_{a} INV_{a} + \sum_{t \in \mathcal{T}} \Delta t \Bigg[ \\ 
&  \sum_{g \in \mathcal{G}} c^{\mathrm{op}}_{g} GEN_{g,t} + \sum_{n \in \mathcal{N}^{\mathrm{cb}}} c^{\mathrm{cb}} RD^{\mathrm{cb}}_{n,t} + \sum_{n \in \mathcal{N}} c^{\mathrm{slack,node}} \left( SLACK^{\mathrm{node}, +}_{n,t} + SLACK^{\mathrm{node}, -}_{n,t} \right) \\ 
& + \sum_{s \in \mathcal{S}} c^{\mathrm{slack,sto}} \left( SLACK^{\mathrm{sto},+}_{s,t} + SLACK^{\mathrm{sto},-}_{s,t} \right)\Bigg] 
\end{aligned} \label{eq:objective_function} 
\end{equation}

Equation~\eqref{eq:max_inv} limits investment in each candidate asset by its maximum installable capacity. Eqs.~\eqref{eq:total_capacity_inv} and ~\eqref{eq:total_capacity_fixed} define the total available capacity as the sum of existing and, if applicable, newly installed capacity. All capacity expansion decisions are modeled as continuous variables. Scenario-specific constraints fix or release individual investment variables and, in the Siting scenarios, constrain the total capacity of the respective flexibility technology to the level obtained from the European optimization.

\begin{subequations}\label{eq:investments} 
\begin{gather}
0 \leq INV_{a} \leq inv^{\mathrm{max}}_{a} \qquad \forall a \in \mathcal{A}^{\mathrm{inv}}, \label{eq:max_inv} \\
CAP_{a} = cap^{\mathrm{exist}}_{a} + INV_{a} \qquad \forall a \in \mathcal{A}^{\mathrm{inv}}, \label{eq:total_capacity_inv} \\
CAP_{a} = cap^{\mathrm{exist}}_{a} \qquad \forall  a \in \mathcal{A} \setminus \mathcal{A}^{\mathrm{inv}}. \label{eq:total_capacity_fixed}
\end{gather}
\end{subequations}

Power flows through network branches are limited by maximum power capacities as stated in Equation \ref{eq:max_pf}. To approximate operational security margins without explicitly modeling N-1 contingencies, the usable capacities of AC lines and transformers are limited to 70\% of their nominal thermal ratings. 

Kirchhoff's voltage law is enforced through the cycle flow constraints in Equation~\eqref{eq:pf_cycle}. We limit transmission expansion to existing corridors. To keep the optimization problem linear, the transmission expansion variables $INV_{b}$ are continuous. They can thereby only alter the feasible transfer capacities in the existing corridors without modifying their effective reactances.

In the European zonal model, the optimization of power flows between the aggregated bidding zones only considers Equation \ref{eq:max_pf} but not Equation~\eqref{eq:pf_cycle}, thereby following an NTC-based modeling approach.

\begin{subequations}\label{eq:networks} 
\begin{gather}
- \rho_{b} CAP_{b} \leq F_{b,t} \leq \rho_{b} CAP_{b} \qquad \forall b \in \mathcal{B},\; t \in \mathcal{T}, \label{eq:max_pf} \\
\sum_{b \in \mathcal{B}^{c}} \gamma_{b,c} x_{b} F_{b,t} = 0 \qquad \forall c \in \mathcal{C},\; t \in \mathcal{T}. \label{eq:pf_cycle}
\end{gather}
\end{subequations}

Eqs.~\eqref{eq:power_limit_gen_th} and ~\eqref{eq:power_limit_gen_res} limit thermal and renewable generation by their available capacities. Renewable availability additionally depends on the site- and time-specific capacity factors. Across all scenarios of the German nodal optimization, we fix the output of renewable generation units to their optimized values from the European zonal optimization, but introduce free-of-charge curtailment variables as stated in ~\eqref{eq:res_curtailment}. This allows us to compare curtailments levels across the different scenarios.

\begin{subequations}\label{eq:generators} 
\begin{gather}
GEN_{g,t} \leq CAP_{g} \qquad \forall g \in \mathcal{G}^{\mathrm{th}},\; t \in \mathcal{T}, \label{eq:power_limit_gen_th} \\
GEN_{g,t} \leq cf_{g,t} CAP_{g} \qquad \forall g \in \mathcal{G}^{\mathrm{res}},\; t \in \mathcal{T}, \label{eq:power_limit_gen_res} \\
GEN_{g,t} = gen^{\mathrm{ref}}_{g,t} - CURT_{g,t} \qquad \forall g \in \mathcal{G}^{\mathrm{res}},\; t \in \mathcal{T}. \label{eq:res_curtailment}
\end{gather}
\end{subequations}

Eqs.~\eqref{eq:power_limit_ch_sto} and \eqref{eq:power_limit_dch_sto} restrict storage charging and discharging power, respectively. Eqs.~\eqref{eq:sto_level_max} and \eqref{eq:sto_level_min} bound the storage energy level to a fraction of the energy capacity, which is derived from installed power capacity and the technology-specific energy-to-power ratio. Equation~\eqref{eq:sto_level} describes the intertemporal storage-energy balance and accounts for natural inflows, round-trip efficiency, spillage, and feasibility slack. Storage spillage is bounded by the natural inflow for hydro storage units, and set to zero for battery storage units, cf, Eqs, ~\eqref{eq:sto_spillage_max_hydro} and \eqref{eq:sto_spillage_max_bat}. Eqs.~\eqref{eq:sto_level_ini} and \eqref{eq:sto_level_end} impose storage levels of 50\% of energy capacity at the first and last hours of the planning horizon. Equation~\eqref{eq:hydro_weekly_reset} enforces the storage energy levels of hydro storage units to equal the optimized levels from the European zonal optimization. 

\begin{subequations}\label{eq:storages} 
\begin{gather}
CH_{s,t} \leq CAP_{s} \qquad \forall s \in \mathcal{S},\; t \in \mathcal{T}, \label{eq:power_limit_ch_sto} \\
DCH_{s,t} \leq CAP_{s} \qquad \forall s \in \mathcal{S},\; t \in \mathcal{T}, \label{eq:power_limit_dch_sto} \\
E_{s,t} \leq \overline{e}_{s} ep_{s} CAP_{s} \qquad \forall s \in \mathcal{S},\; t \in \mathcal{T}, \label{eq:sto_level_max} \\
E_{s,t} \geq \underline{e}_{s} ep_{s} CAP_{s} \qquad \forall s \in \mathcal{S},\; t \in \mathcal{T}, \label{eq:sto_level_min} \\
\begin{aligned} 
E_{s,t} = E_{s,t-1} + \Delta t \Big(i_{s,t} + \eta^{\mathrm{sto}}_{s} CH_{s,t} - DCH_{s,t} - SPILL_{s,t} + SLACK^{\mathrm{sto},+}_{s,t} - SLACK^{\mathrm{sto},-}_{s,t} \Big) \\ \qquad \forall s \in \mathcal{S},\; t \in \mathcal{T} \setminus \{t_0\}, \label{eq:sto_level}
\end{aligned} \\
SPILL_{s,t} \leq i_{s,t} \qquad \forall s \in \mathcal{S}^{\mathrm{hydro}},\; t \in \mathcal{T}, \label{eq:sto_spillage_max_hydro} \\
SPILL_{s,t} = 0 \qquad \forall s \in \mathcal{S}^{\mathrm{bat}},\; t \in \mathcal{T}, \label{eq:sto_spillage_max_bat} \\
E_{s,t_0} = 0.5 \, ep_s CAP_s \qquad \forall s \in \mathcal{S}, \label{eq:sto_level_ini} \\
E_{s,t_T} = E_{s,t_0} \qquad \forall s \in \mathcal{S}, \label{eq:sto_level_end} \\
E_{s,t^{\mathrm{end}}_{w}} = e^{\mathrm{ref}}_{s,t^{\mathrm{end}}_{w}} \qquad \forall s \in \mathcal{S}^{\mathrm{hydro}},\; w \in \mathcal{W}. \label{eq:hydro_weekly_reset}
\end{gather}
\end{subequations}

Equation~\eqref{eq:power_limit_el} limits the level of electrolysis of every electrolyzer to its available capacity.

\begin{equation}
EL_{e,t} \leq CAP_{e} \qquad \forall e \in \mathcal{E},\; t \in \mathcal{T}. \label{eq:power_limit_el} 
\end{equation}

Equation~\eqref{eq:power_bal} enforces nodal electricity balances and thus Kirchhoff's current law at every electricity network node and time step. Equation~\eqref{eq:hydrogen_bal} requires hydrogen production to satisfy hydrogen demand at hydrogen network node and every time step. 

The electricity node balance of the nodal capacity expansion problem considers the optimized cross-border electricity exchanges $cb_{n,t}$ from the European zonal optimization but allows reducing these against the penalty cost $c^{\mathrm{cb}}$. In contrast, the European zonal model does not consider any electricity exchanges with non-European countries, i.e. Equation~\eqref{eq:cb_internal_nodes} applies to all electricity nodes.

\begin{subequations}\label{eq:balances} 
\begin{gather}
\begin{aligned} 
& \sum_{g \in \mathcal{G}_{n}} GEN_{g,t} + \sum_{s \in \mathcal{S}_{n}} \left( DCH_{s,t} - CH_{s,t} \right) + \sum_{b \in \delta^{\mathrm{in}}(n)} F_{b,t} - \sum_{b \in \delta^{\mathrm{out}}(n)} F_{b,t} - \sum_{e \in \mathcal{E}_{n}} EL_{e,t} \\ &= d_{n,t} + cb_{n,t} - \sigma^{\mathrm{cb}}_{n,t} RD^{\mathrm{cb}}_{n,t} + SLACK^{\mathrm{node},-}_{n,t} - SLACK^{\mathrm{node},+}_{n,t} 
\end{aligned}
\qquad \forall n \in \mathcal{N}^{\mathrm{el}},\; t \in \mathcal{T}, \label{eq:power_bal} \\
cb_{n,t} = 0 \qquad \forall n \in \mathcal{N}^{\mathrm{el}} \setminus \mathcal{N}^{\mathrm{cb}},\; t \in \mathcal{T},  \label{eq:cb_internal_nodes} \\ 
0 \leq RD^{\mathrm{cb}}_{n,t} \leq \left| cb_{n,t} \right| \qquad \forall n \in \mathcal{N}^{\mathrm{cb}},\; t \in \mathcal{T}, \label{eq:cb_redispatch_limit} \\
\sum_{e \in \mathcal{E}_{n}} \eta^{\mathrm{el}}_{e} EL_{e,t} = h_{n,t} + SLACK^{\mathrm{node},-}_{n,t} - SLACK^{\mathrm{node},+}_{n,t} \qquad \forall n \in \mathcal{N}^{\mathrm{hy}},\; t \in \mathcal{T}. \label{eq:hydrogen_bal}
\end{gather}
\end{subequations}

 In scenarios in which electrolyzer dispatch is optimized, Equation~\eqref{eq:hydrogen_bal} is replaced by Equation~\eqref{eq:weekly_hydrogen_bal}, which only enforces the hydrogen demand to be satisfied in every week but not in every hour. In the European zonal model, we only enforce total hydrogen demand to be satisfied within the target year, while demand can also be shifted between weeks.
 
\begin{equation}
 \sum_{t \in \mathcal{T}_{w}} \sum_{e \in \mathcal{E}_{n}} \eta^{\mathrm{el}}_{e} EL_{e,t} = \sum_{t \in \mathcal{T}_{w}} h_{n,t} - \Big(SLACK^{\mathrm{node},+}_{n,t} + SLACK^{\mathrm{node},-}_{n,t}\Big) \qquad \forall n \in \mathcal{N}^{\mathrm{hy}},\; w \in \mathcal{W}. \label{eq:weekly_hydrogen_bal}
\end{equation}

All capacity, dispatch, cross-border exchange reduction, and feasibility slack variables are continuous and nonnegative. Power-flow variables are continuous and may take positive or negative values depending on the predefined orientation of the corresponding transmission branch.

\begin{subequations}\label{eq:domains} 
\begin{gather}
CAP_{a} \in \mathbb{R}_{\geq 0}, \qquad \forall a \in \mathcal{A}. \label{eq:domain_capacity} \\
GEN_{g,t} \in \mathbb{R}_{\geq 0} \qquad \forall g \in \mathcal{G},\; t \in \mathcal{T}, \label{eq:domain_generation} \\
CURT_{g,t} \in \mathbb{R}_{\geq 0} \qquad \forall g \in \mathcal{G}^{\mathrm{res}},\; t \in \mathcal{T}, \label{eq:domain_res_generation} \\
CH_{s,t}, DCH_{s,t}, SPILL_{s,t}, E_{s,t}, SLACK^{\mathrm{sto},+}_{s,t}, SLACK^{\mathrm{sto},-}_{s,t} \in \mathbb{R}_{\geq 0} \qquad \forall s \in \mathcal{S},\; t \in \mathcal{T}, \label{eq:domain_storage} \\
EL_{e,t} \in \mathbb{R}_{\geq 0} \qquad \forall e \in \mathcal{E},\; t \in \mathcal{T}, \label{eq:domain_electrolyzer} \\
RD^{\mathrm{cb}}_{n,t} \in \mathbb{R}_{\geq 0} \qquad \forall n \in \mathcal{N}^{\mathrm{cb}},\; t \in \mathcal{T}, \label{eq:domain_redispatch} \\
SLACK^{\mathrm{node},+}_{n,t}, SLACK^{\mathrm{node},-}_{n,t} \in \mathbb{R}_{\geq 0} \qquad \forall n \in \mathcal{N},\; t \in \mathcal{T}, \label{eq:domain_node_slack} \\
F_{b,t} \in \mathbb{R} \qquad \forall b \in \mathcal{B},\; t \in \mathcal{T}. \label{eq:domain_flow}
\end{gather}
\end{subequations}

\subsection{Stabilized Benders decomposition} \label{subsec:benders_decomp} 
The nodal capacity expansion problem described in Section~\ref{subsec:model_formulation} contains investment and operational decisions for a large transmission network and 8,760 hourly time steps. Solving the resulting linear problem monolithically is computationally challenging. However, once investment decisions and the storage levels linking consecutive temporal subperiods are fixed, the remaining operational decisions can be optimized independently for each subperiod. We exploit this structure through Benders decomposition \cite{Benders1962}. Let $y$ denote the complicating variables and let $x_q$ denote the operational variables associated with subperiod $q \in \mathcal{Q}$. The capacity expansion problem can be written in the generic form

\begin{subequations} \label{eq:general_form} 
\begin{align} 
\min_{y,x_q} \quad & c_y^{\mathsf{T}}y + \sum_{q \in \mathcal{Q}} c_{x,q}^{\mathsf{T}}x_q, \label{eq:general_objective} \\ 
\text{s.t.} \quad & Ay \leq h, \label{eq:general_master_constraints} \\
& B_qx_q + D_qy \leq b_q, \qquad q \in \mathcal{Q}, \label{eq:general_linking_constraints} \\ 
& y \in \mathcal{Y}, x_q \in \mathcal{X}_q, \quad q \in \mathcal{Q}. 
\label{eq:general_domains} 
\end{align} 
\end{subequations}

Here, $y$ comprises the decision variables that link different subperiods. In our capacity expansion problem formulation, these are the investment variables and, depending on the scenario, the battery storage levels at the last hours of consecutive subperiods. The variables $x_q$ comprise the generation, storage operation, electrolyzer dispatch, power flows, cross-border redispatch, and feasibility slack variables associated with subperiod $q$. Benders decomposition separates Eqs.~\eqref{eq:general_form} into a master problem and one operational subproblem for each subperiod. At iteration $k$, the master problem determines a candidate solution $y^k$. For this solution, the operational subproblem of subperiod $q$ is

\begin{equation} 
\begin{aligned} Q_q(y^k) = \min_{x_q} \quad & c_{x,q}^{\mathsf{T}}x_q \\ 
\text{s.t.} \quad & B_qx_q \leq b_q-D_qy^k, \qquad (\lambda_q^k) \\ 
& x_q \in \mathcal{X}_q. 
\end{aligned} 
\label{eq:general_sp} 
\end{equation}

Because the subproblems are independent conditional on $y^k$, they can be solved in parallel, leveraging computational efficiency. Their dual solutions define optimality cuts that approximate the subperiod-specific operating cost $Q_q(y)$ in the master problem, represented by $\Theta_q$. Using the dual solution $\lambda_q^k$ of subproblem $q$ in iteration $k$, the corresponding optimality cut is written as 

\begin{equation} 
\Theta_q \geq \left(\lambda_q^k\right)^{\mathsf{T}} \left(b_q-D_qy\right), \qquad q \in \mathcal{Q}. \label{eq:bd_cut} 
\end{equation} 

The master problem is therefore
\begin{equation} 
\begin{aligned}
\min_{y,\Theta_q} \quad & c_y^{\mathsf{T}}y + \sum_{q \in \mathcal{Q}}\Theta_q \\
\text{s.t.} \quad & Ay \leq h, \\ & \Theta_q \geq \left(\lambda_q^j\right)^{\mathsf{T}} \left(b_q-D_qy\right), \qquad q \in \mathcal{Q}, \; j=1,\ldots,k, \\ 
& y \in \mathcal{Y}, \\
& \Theta \in \mathbb{R}_{\geq 0}. 
\end{aligned} 
\label{eq:general_mp} 
\end{equation}

The master problem's objective provides a lower bound on the optimal objective value. Solving all subproblems for the candidate solution $y^k$ provides an upper bound, with

\begin{equation} 
UB^k = c_y^{\mathsf{T}}y^k + \sum_{q \in \mathcal{Q}}Q_q(y^k). \label{eq:upper_bound} 
\end{equation}

The algorithm terminates when the relative difference between the upper and lower bound falls below a prescribed convergence tolerance. After the theory of Benders decomposition, one can also formulate a feasibility cut if a subproblem becomes infeasible in any iteration. Because feasibility slack variables ensure that every operational subproblem of the capacity expansion problem remains feasible, we only include optimality cuts in this general notation. 

Applying temporal decomposition on the capacity expansion problem, we divide the planning horizon of target year 2040 into 52 weekly subperiods. All investment decision variables are solved in the master problem. In scenarios with optimized battery dispatch, the battery storage levels at the end of each week are also solved in the master problem variables as they link the operational subproblems of consecutive weeks via the storage energy balance Equation ~\eqref{eq:sto_level}. The remaining operational variables and constraints are assigned to the weekly subproblems. 

Standard Benders decomposition can exhibit unstable progress because successive cuts may cause large changes in the candidate master solution. We therefore stabilize the decomposition using the level-bundle method (\cite{Lemarechal1995}). The method restricts the original master objective to a level between the current lower and upper bounds and selects the point within this level set that is closest to a feasible reference solution $y^{\mathrm{ref}}$. The stabilized master problem is defined as per Equation ~\eqref{eq:stabilized_mp}. 

The parameter $\alpha \in (0,1)$ determines the position of the level between the incumbent bounds. The reference solution is updated whenever a candidate solution improves the incumbent upper bound. 
To define a reference solution for the first iteration, we solve the monolithic formulation of the capacity expansion problem using a reduced temporal resolution of 6 hours. Furthermore, in this initial solve, we neglect the cycle flow Equation ~\eqref{eq:pf_cycle} to reduce computational burden.

\begin{equation} 
\begin{aligned} 
\min_{y,\Theta_q} \quad & \frac{1}{2} \left\lVert y-y^{\mathrm{ref}}\right\rVert_2^2 \\ 
\text{s.t.} \quad & Ay \leq h, \\ 
& \Theta_q \geq \left(\lambda_q^j\right)^{\mathsf{T}} \left(b_q-D_qy\right), \qquad q \in \mathcal{Q}, \; j=1,\ldots,k, \\ 
& c_y^{\mathsf{T}}y + \sum_{q \in \mathcal{Q}}\Theta_q \leq LB^k + \alpha \left( UB^k-LB^k \right), \\ 
& y \in \mathcal{Y}, \\
& \Theta \in \mathbb{R}_{\geq 0}. 
\end{aligned} 
\label{eq:stabilized_mp} 
\end{equation}

Rather than using a fixed level parameter, we adapt $\alpha$ based on the ratio of the actual and predicted improvement as proposed by \cite{Zhang2024}. The actual improvement corresponds to the deviation of the UB determined for the reference solution $UB_{ref}$ to the incumbent $UB^{k}$. The predicted improvement is calculated as the difference between $UB_{ref}$ and the RHS of the level-set constraint. If the actual improvement is aligned with the predicted improvement by more than 75\%, $\alpha$ is increased. Analogously, $\alpha$ is decreased if the actual improvement corresponds to less than 25\%, $\alpha$ is decreased. We refer to \cite{Zhang2024}, Algorithm 2, for the logarithmic details on how $\alpha$ is updated. In our implementation, we restrict the parameter to $\alpha^{k}\in[\alpha^{\min},\alpha^{\max}]$, with $\alpha^{\min}=0.05$ and $\alpha^{\max}=0.75$, and begin with $\alpha^{k=0} = 0.2$. 

As an additional acceleration measure, we apply the in--out strategy proposed by \cite{Ben-Ameur2007}. Instead of evaluating the subproblems directly at the incumbent solution $y^{k}$ obtained from the stabilized master problem, we use the convex combination
\begin{equation}
\widetilde{y}^{k} = \beta y^{k} + (1-\beta)y^{\mathrm{ref}}, \qquad \beta = 0.5, 
\label{eq:convex_combination_compl_vars}
\end{equation}

where $y^{\mathrm{ref},k}$ is the current feasible reference solution. The weekly subproblems are solved for $\widetilde{y}^{k}$, and their dual solutions are used to generate Benders cuts. This approach is intended to reduce oscillations in the complicating variables while preserving the validity of the generated cuts. Although we do not provide a separate convergence proof for the combined stabilization procedure, solution quality is certified by the valid lower and upper bounds.

We refer to \ref{sec:appendix_benders} for a detailed description of the technical implementation of stabilized Benders decomposition. Applying the described stabilized Benders algorithm on our scenarios allows us solving every scenario within less than 12 hours. 

\section{Results}\label{sec:results}
In the following, we present the results of the European zonal optimization and the scenario analysis performed on the German nodal model. For the European results, we focus on the optimized installed capacities in Germany as these represent the basis for the nodal German optimization. The results of the nodal optimizations not only cover the differences in objective cost and expansion plans but also provide insights into system operation at selected houry.

\subsection{Results of European zonal optimization}
The European zonal optimization provides the broader system context for the subsequent German nodal analysis. It determines generation, battery storage, and electrolyzer capacities, hourly dispatch, and cross-border electricity exchanges at the bidding-zone level. Selected results are subsequently transferred to the German nodal model. Table~\ref{tab:results_european_model} summarizes the resulting technology capacities in Germany. 

The installed capacities of solar PV, onshore wind, and offshore wind are constrained to their respective 2040 targets of 400~GW, 160~GW, and 55~GW. Subject to these targets and the remaining model assumptions, the European optimization yields 112.3~GW of battery storage capacity and 35~GW of electrolyzer capacity in Germany. 

In addition to the prescribed renewable capacities, the European optimization retains gas-fired generation capacity in Germany, corresponding to 12.7~GW of investment beyond the pre-existing capacity of 27.6~GW. Germany is a net importer of electricity in the European optimization, with annual net imports of 134.4~TWh. It should be noted that electricity can be exchanged between bidding zones, whereas hydrogen cannot. Consequently, some imported electricity may be used for domestic hydrogen production, which may increase Germany's net electricity imports relative to a system representation that also permits cross-border hydrogen exchange.

\begin{table}[pos=h]
\small
\caption{Installed technology capacities in German nodal model}\label{tab:results_european_model}
    \begin{tabularx}{0.6\textwidth}{l c c}
    \toprule
    Technology & \makecell{Pre-existing\\capacity [GW]} & \makecell{Total 2040\\capacity [GW]} \\ 
    \midrule 
    Gas-fired generation & 27.6 & 40.3 \\ 
    Solar PV & 25.5 & 400 \\ 
    Onshore wind & 39.3 & 16 \\ 
    Offshore wind & 9.7 & 55 \\ 
    Biomass & 2.3 & 2.3 \\ 
    Run-of-river hydropower & 4.8 & 4.8 \\ 
    Battery storage systems & 0.0 & 112.3 \\ 
    Electrolyzers & 0.0 & 35 \\
    \bottomrule
  \end{tabularx}
\end{table}

\subsection{Results of scenario analysis with German nodal model}\label{tab:results_german_model}
Building on the European optimization results, we investigate the effects of battery and electrolyzer flexibility in the German nodal model. We first present the results of the Grid Expansion scenario, followed by an assessment of the individual and combined effects of battery and electrolyzer flexibility.

\subsubsection{Grid Expansion scenario}
The Grid Expansion scenario serves as the reference case for the subsequent scenario comparisons.  In the Grid Expansion scenario, AC transmission expansion is optimized jointly with thermal generation dispatch, hydro storage dispatch, renewable curtailment, cross-border exchange reduction, and the use of feasibility slack variables. By contrast, battery storage and electrolyzer dispatch remain fixed at the profiles obtained from the European optimization.

\begin{figure}[pos=H]
    \centering
    \begin{subfigure}[b]{.35\textwidth}
        \centering
          \includegraphics[width=\linewidth]{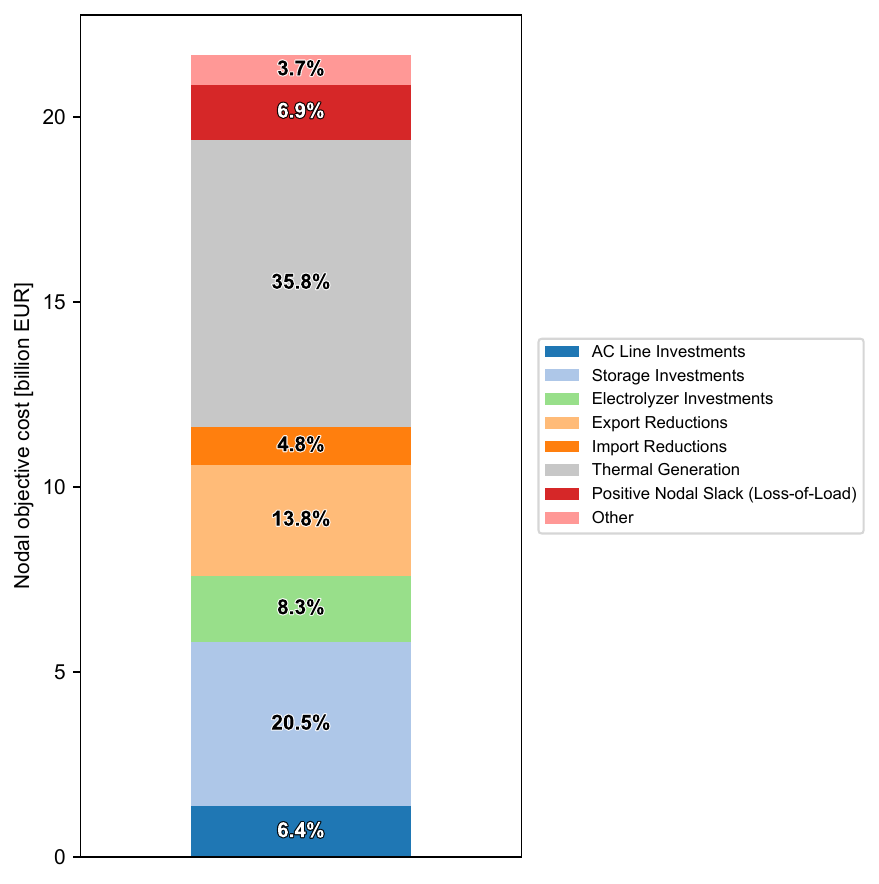}
          \caption{Nodal objective cost composition}
          \label{fig:objective_cost_shares_grid_expansion}
    \end{subfigure}
    \begin{subfigure}[b]{.35\textwidth}
        \centering
          \includegraphics[width=\linewidth]{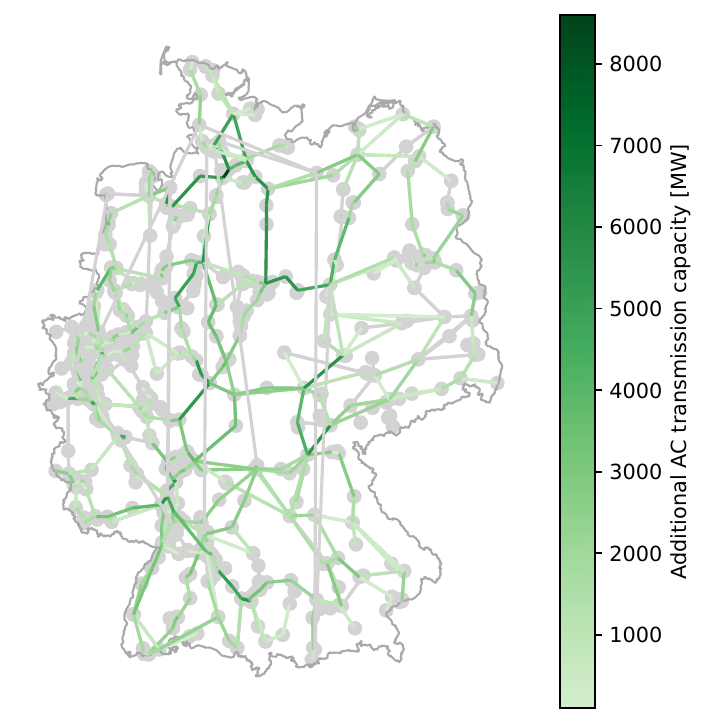}
          \caption{Additional AC line transmission capacities}
          \label{fig:scenario_grid_expansion}
    \end{subfigure}
    \caption{Cost composition and spatial distribution of AC transmission expansion in the Grid Expansion scenario}
    \label{fig:results_grid_expansion}
\end{figure}

Figure~\ref{fig:objective_cost_shares_grid_expansion} presents the composition of the objective cost in the Grid Expansion scenario. To ensure comparability with the cost of the other scenarios, we also add investment cost for battery and electrolyzer capacities to this cost breakdown despite these being determined by the European zonal model for this scenario. Across all scenarios, we can thereby compare annualized investment costs for transmission, storage, and electrolyzer technologies, operating costs, and costs associated with deviations from cross-border exchange profiles and feasibility slack variables. Throughout the following analysis, we refer to this set of costs as \textit{nodal objective cost}. 

For readability, cost components accounting for less than 3\% of the nodal objective costs are aggregated under \textit{Other}. Since the nodal objective cost does not account for all costs of the German electricity system, particularly the investment costs of generation capacities and existing transmission infrastructure, it does not represent total annualized system costs.

Nodal objective costs amount to 21.7~billion EUR in the Grid Expansion scenario. Battery storage and electrolyzer capacities are fixed to the capacities obtained from the European optimization. Despite them not being optimized with the Grid Expansion scenario, we include these in the nodal objective costs to ensure comparability with the subsequent scenarios in which the corresponding capacity decisions are optimized within the German nodal model.

Variable cost of thermal generation are the largest individual cost component. Because battery storage and electrolyzer dispatch remain fixed, internal transmission congestion is addressed primarily through thermal redispatch, renewable curtailment, short-term hydro storage redispatch, transmission expansion, and reductions in the cross-border exchange reference profiles. The scenario results in 59.6~TWh of renewable curtailment and a cumulative reduction of 14.9~TWh and 5.2~TWh of electricity exports and imports. As described in subsection \ref{subsec:method_german_model}, in all scenarios renewable generation is not assigned a direct penalty cost and therefore does not appear as a separate component in the cost comparison. Nodal or storage balance feasibility slack accounts to a total of 183.3~GWh, corresponding to 0.01\% of annual electricity demand. 

In total, the Grid Expansion scenario requires 29,195~GWkm of additional AC lines, corresponding to annualized cost of 1.38 billion EUR. Figure~\ref{fig:scenario_grid_expansion} shows the spatial distribution of the additional AC line transmission capacity obtained in the Grid Expansion scenario. Corridors with expansion of less than 100 MW are shown in gray, while candidate corridors with higher expansion are shown in green. The color scale indicates the total additional capacity per corridor. Substantial expansion occurs along several north-south corridors, reflecting the geographical separation between the high offshore and onshore wind capacities in northern Germany and major demand centers in western and southern Germany. The results also indicate considerable reinforcement of west-east corridors, demonstrating that the required grid development is not confined to the transport of electricity from north to south. 

\subsubsection{Impact of battery storage flexibility}
In the following, we analyze how different degrees of battery storage flexibility affect nodal objective costs and transmission expansion requirements. In the least flexible battery scenario, we optimize battery dispatch while retaining the spatial distribution used in the Grid Expansion scenario, in which capacities are distributed evenly among the eligible connection points. We subsequently allow the 112.3~GW of battery capacity obtained from the European optimization to be spatially reallocated and, in the final battery scenario, allow total battery capacity to vary. We then use the high spatial resolution of the German nodal model to examine how the resulting investment decisions affect system operation during selected hours.

\paragraph{Nodal objective cost and invested capacities}

\begin{figure}[pos=H]
  \centering 
  \includegraphics[width=0.8\linewidth]{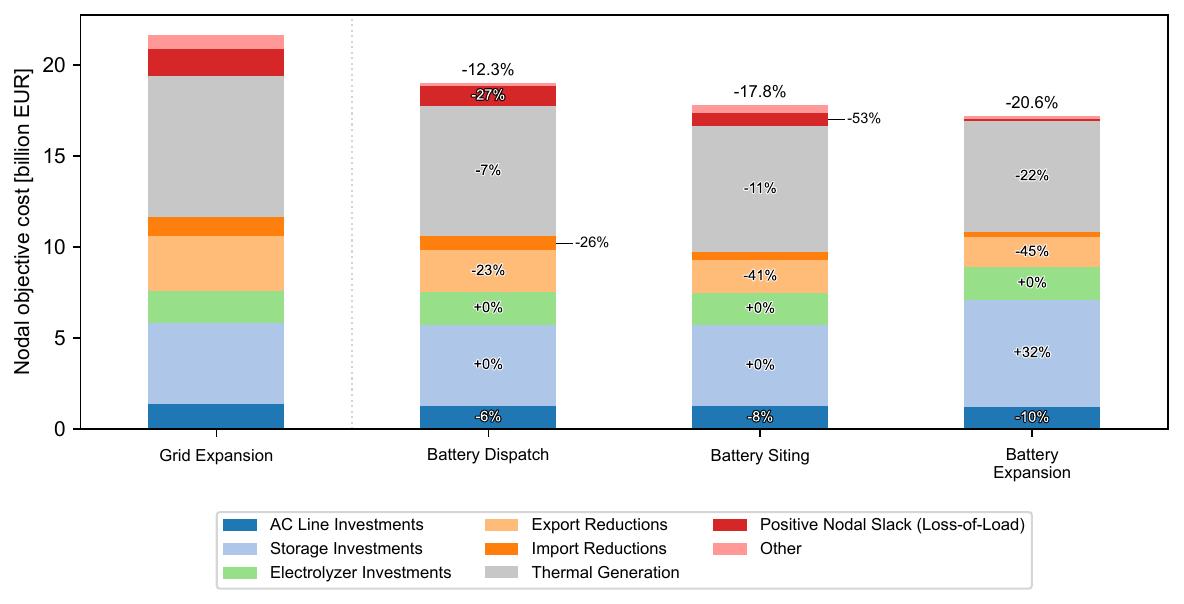}
  \caption{Comparison of nodal objective cost and relative changes in cost components in scenarios with battery flexibility}
  \label{fig:objective_costs_battery_scenarios}
\end{figure}

Figure~\ref{fig:objective_costs_battery_scenarios} compares nodal objective costs and their composition across the battery flexibility scenarios. The percentages above the bars indicate changes in nodal objective costs relative to the Grid Expansion scenario, while the percentages within individual cost components indicate changes in the corresponding component. These component-specific changes do not represent shares of scenario-specific nodal objective costs and therefore do not sum to 100\%.

All three battery flexibility scenarios reduce nodal objective costs relative to the Grid Expansion scenario. The reduction increases from 12.3\% in Battery Dispatch to 17.8\% in Battery Siting and 20.6\% in Battery Expansion. Optimizing battery dispatch already provides substantial cost savings, while optimizing their locations and total capacity yields further benefits. 

The largest absolute cost reductions occur in the operating cost of thermal generation, nodal feasibility slack and cross-border exchange reductions. Optimizing battery dispatch already reduces their cost substantially, while additional battery capacities are required to yield higher monetary benefits. In absolute numbers, additional capacities are especially useful to decrease cost for thermal generation, which ultimately results in higher shares of renewable energy in the system. Table~\ref{tab:res_curtailment_battery_scenarios} reports renewable curtailment across the scenarios. In line with the decline in thermal generation cost, renewable curtailment decreases with increased battery flexibility.

Optimizing battery dispatch reduces the AC line expansion amount to 27,562~GWkm, while optimized siting further reduces the amount to 26,980~GWkm. In the Battery Expansion scenario, the remaining AC line expansion amounts to 26,089~GWkm, corresponding to annualized investment costs of 1.23~billion EUR.

The Battery Siting and Battery Expansion scenarios differ in their battery investment and thermal generation costs. Battery Siting retains the 112.3~GW obtained from the European optimization, whereas Battery Expansion installs 148,8~GW. The lower battery capacity in Battery Siting is accompanied by higher thermal generation costs, indicating a trade-off between battery investment and flexible thermal generation. Analogously, substitution effects may occur between investments in battery and grid infrastructure, which rise while the other decreases comparing the Battery Siting and Expansion scenario. 

\begin{table}[pos=H]
\small
\caption{Comparison of renewable energy curtailment in TWh in scenarios with battery flexibility}\label{tab:res_curtailment_battery_scenarios}
    \begin{tabularx}{0.65\textwidth}{c c c c}
    \toprule
     \makecell{Grid Expansion} & \makecell{Battery Dispatch} & \makecell{Battery Siting} & \makecell{Battery Expansion} \\
    \midrule
    65.78 & 58.45 & 54.21 & 45.57\\
    \bottomrule
  \end{tabularx}
\end{table}

In addition to these aggregate results, we examine how grid and battery investments vary spatially. To keep the discussion concise, we focus on the Battery Expansion scenario. Because annualized transformer expansion costs are comparatively small in all scenarios, the following analysis focuses on additional AC line capacity.

\begin{figure}[pos=h]
    \centering
    \begin{subfigure}[b]{.35\textwidth}
        \centering
          \includegraphics[width=\linewidth]{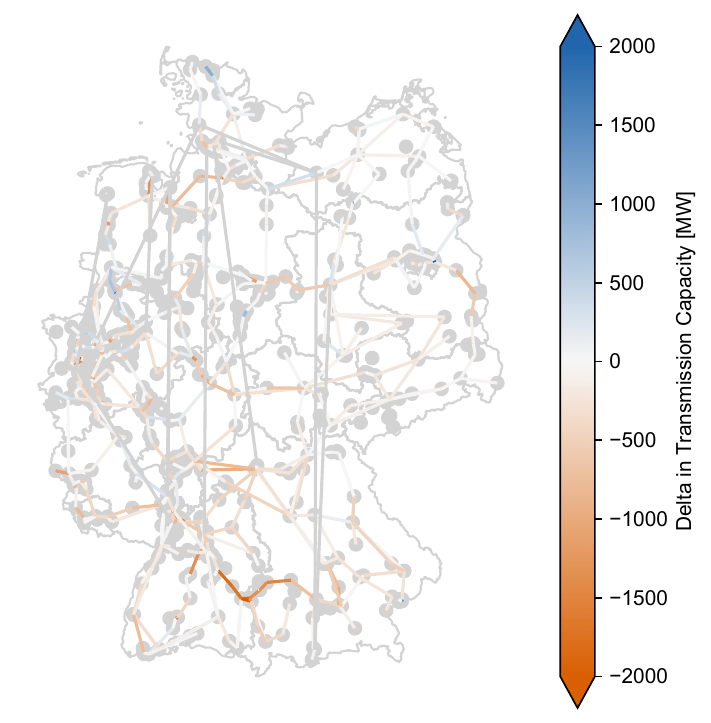}
          \caption{Difference in AC line capacities}
          \label{fig:impact_batteries_nodal_grid_expansion}
    \end{subfigure}
    \begin{subfigure}[b]{.35\textwidth}
        \centering
          \includegraphics[width=\linewidth]{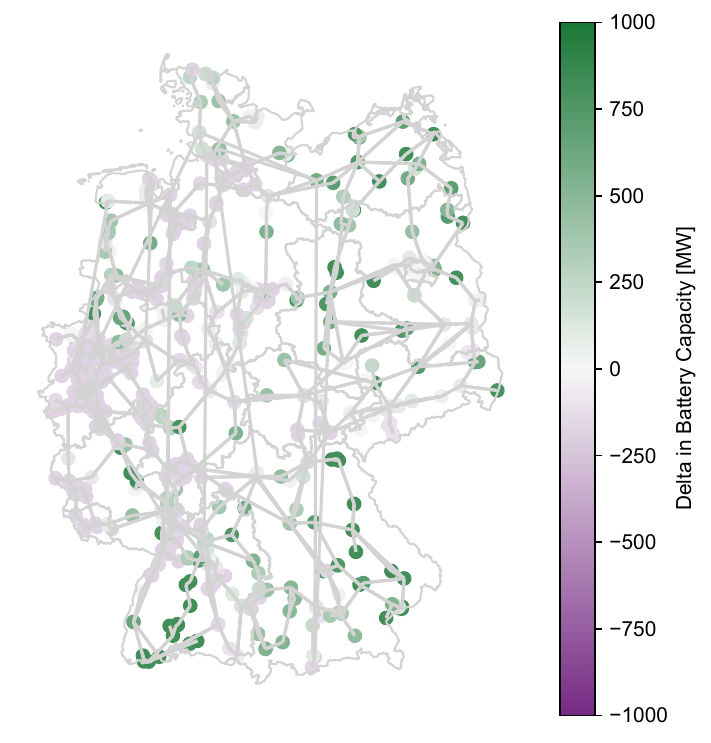}
          \caption{Difference in battery capacities}
          \label{fig:impact_batteries_nodal_storage_expansion}
    \end{subfigure}
    \caption{Difference in nodal capacities between Grid Expansion scenario and Battery Expansion scenario}
    \label{fig:impact_batteries_nodal_capacities}
\end{figure}

Figure~\ref{fig:impact_batteries_nodal_capacities} shows capacity differences calculated as the Battery Expansion result minus the Grid Expansion result on the nodal level. Positive values therefore indicate higher capacities in Battery Expansion, whereas negative values indicate lower capacities. Figure~\ref{fig:impact_batteries_nodal_grid_expansion} shows that optimized battery expansion is associated with lower transmission expansion primarily along east-west corridors and, to a lesser extent, along several north-south corridors in western Germany. At the same time, battery capacity decreases at many western nodes and increases at several eastern and southeastern nodes. This spatial pattern indicates that battery storage can partially substitute for transmission reinforcement along the east-west axis. 

\paragraph{Implications for system operation}
To illustrate why the system benefits from optimized battery dispatch and siting, we examine the operational results at nodal resolution for selected hours. We compare the Grid Expansion and Battery Expansion scenario. A detailed visualization of all 8,760 hours and all scenarios is would require too much space; the selected hours are therefore used to illustrate the operational mechanisms underlying the aggregate investment results. The hours are selected based on the utilization of corridors for which the Grid Expansion scenario requires substantially more transmission capacity than the Battery Expansion scenario. Specifically, we focus on hours in which these additional capacities are highly utilized in the Grid Expansion scenario and examine how battery dispatch changes nodal electricity balances and transmission flows in the Battery Expansion scenario.

For this analysis, the nodal electricity balance is calculated as the sum of generation, storage discharging, storage charging, electrolyzer consumption, electricity demand, feasibility slack, and cross-border electricity exchanges connected to each node. A positive nodal balance denotes a net injection into the transmission network, whereas a negative balance denotes a net withdrawal. Differences in nodal balances between the scenarios must therefore be balanced by corresponding differences in transmission flows. Each plot additionally reports electricity demand and renewable generation by technology relative to annual peak demand and installed capacity, respectively.

\begin{figure}[pos=H]
    \centering
    \includegraphics[width=0.35\linewidth]{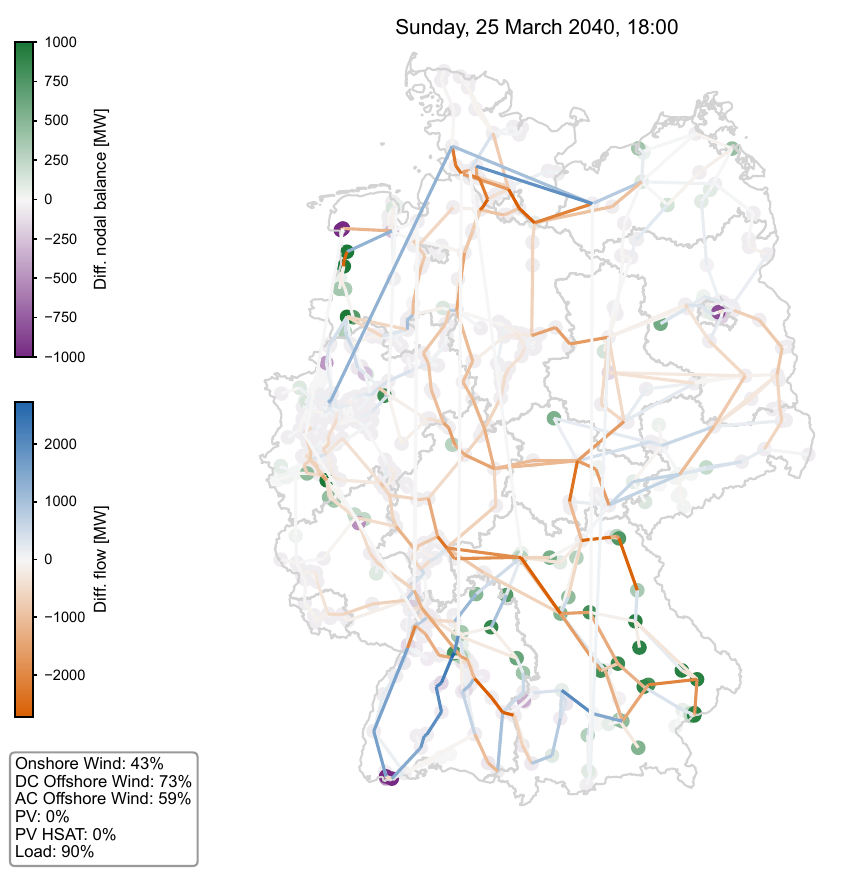}
    \caption{Differences in nodal balances and flows between Grid Expansion and Battery Expansion scenarios at hour 2034}
    \label{fig:nodal_diff_hour_2034}
\end{figure}

Figure~\ref{fig:nodal_diff_hour_2034} shows the differences in nodal balances and absolute transmission flows during hour 2034, corresponding to 18:00 on Sunday, 25 March 2040. Differences are calculated as the Battery Expansion result minus the Grid Expansion result. Positive values therefore indicate higher values in the Battery Expansion scenario, whereas negative values indicate higher values in the Grid Expansion scenario. This hour is characterized by high wind generation, no solar PV generation, and electricity demand equaling 90\% of the annual peak load. In Germany, DC-connected offshore wind farms are located in the North Sea, whereas AC-connected offshore wind farms are located in the Baltic Sea. The resulting concentration of wind generation in northern Germany, combined with high electricity demand, creates substantial transmission requirements toward demand centers in western and southern Germany.

Figure~\ref{fig:nodal_diff_hour_2034} shows pronounced differences in nodal balances and absolute transmission flows in southern Germany, particularly in Bavaria. Differences are also visible along selected east-west corridors and at individual northern nodes. Several corridors for which the Grid Expansion scenario requires more transmission capacity carry lower absolute flows in the Battery Expansion scenario. The largest reductions occur within Bavaria and on corridors connecting Bavaria to neighboring regions. At the same time, nodal net injections are higher at several Bavarian nodes in the Battery Expansion scenario.

\begin{figure}[pos=h]
    \centering
    \begin{subfigure}[b]{.35\textwidth}
        \centering
          \includegraphics[width=\linewidth]{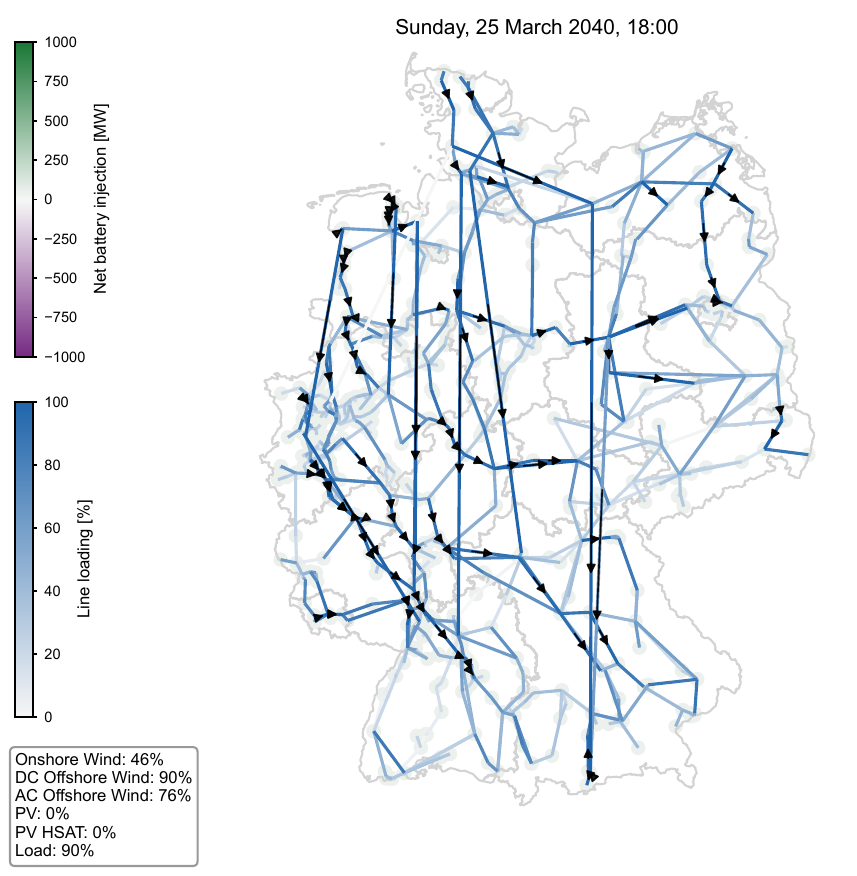}
          \caption{Grid Expansion}
          \label{fig:delta_battery_dispatch_2034_grid_expansion}
    \end{subfigure}
    \begin{subfigure}[b]{.35\textwidth}
        \centering
          \includegraphics[width=\linewidth]{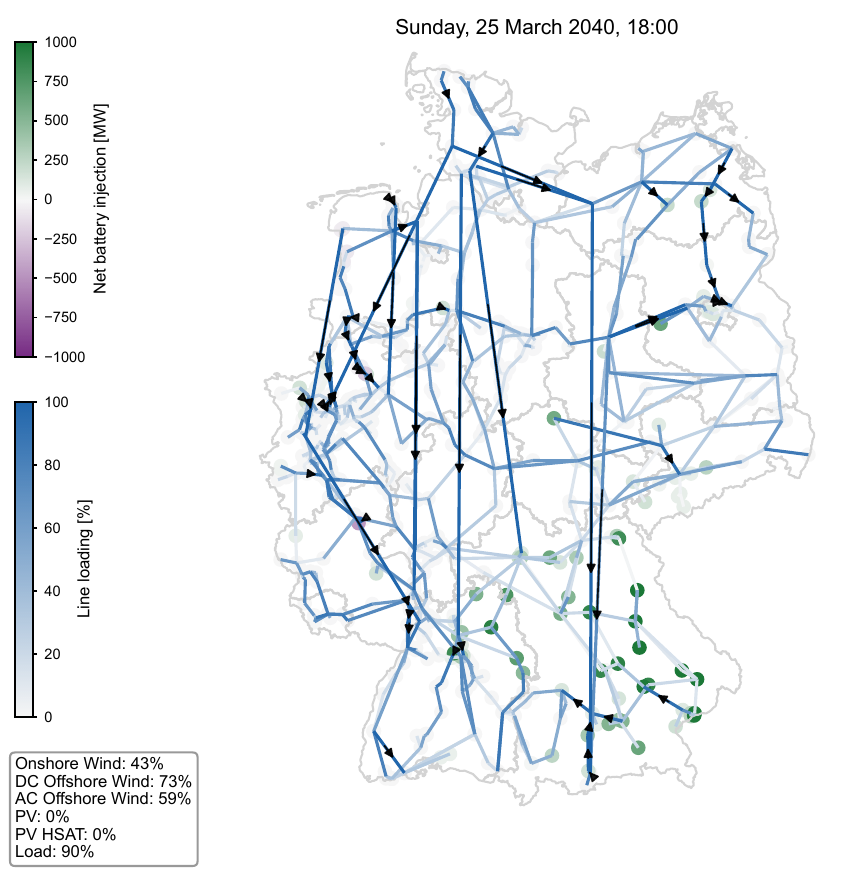}
          \caption{Battery Expansion}
          \label{fig:delta_battery_dispatch_2034_battery_expansion}
    \end{subfigure}
    \caption{Net battery injections and transmission line loading during hour 2034}
    \label{fig:delta_battery_dispatch_2034}
\end{figure}

To identify the source of these differences, Figure~\ref{fig:delta_battery_dispatch_2034} compares net battery injections and transmission line loading in the two scenarios. Positive battery injections indicate discharging, whereas negative values indicate charging. Line colors indicate utilization relative to usable transmission capacity. Because line loading does not convey the direction of power flows, arrows indicate the flow direction on lines loaded above 90\%. The number and geographical distribution of these arrows therefore also indicate where the network operates close to its usable capacity.

In the Grid Expansion scenario, many lines in western Germany and along the east-west axis are loaded above 90\% of their usable capacity. The flow directions indicate substantial electricity transport from the northwestern coastal region toward western and southern Germany, consistent with the high offshore wind generation during this hour. Batteries discharge at nearly all eligible nodes. Because battery capacities are distributed evenly among eligible connection points in the Grid Expansion scenario, regions with a high density of network nodes also contain a comparatively large share of the total battery capacity. Part of the resulting battery discharge must therefore be transported to demand centers in other regions.

In the Battery Expansion scenario, fewer lines are loaded above 90\% of their usable capacity, particularly within and toward Bavaria. The siting optimization places substantial battery capacity at selected Bavarian nodes, where batteries discharge during the analyzed hour. These local injections reduce electricity imports into the region and relieve several highly utilized transmission corridors. The hour therefore illustrates how optimized battery siting and dispatch can substitute for part of the transmission expansion required.

\begin{figure}[pos=h]
    \centering
    \includegraphics[width=0.35\linewidth]{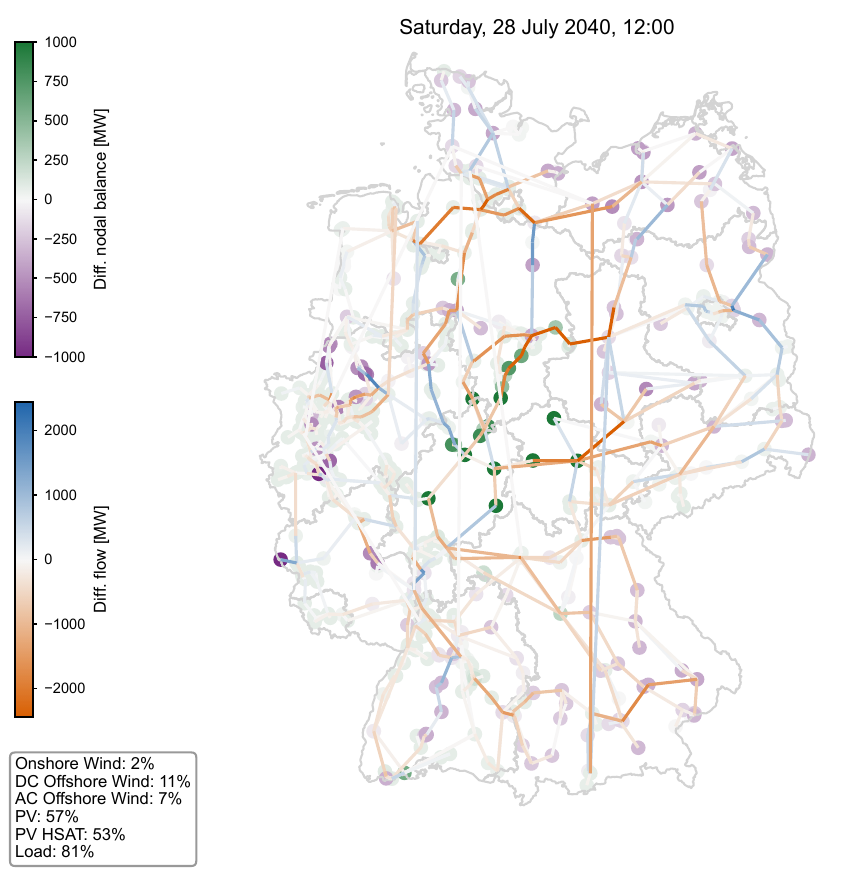}
    \caption{Differences in nodal balances and flows between Grid Expansion and Battery Expansion scenarios at hour 5028}
    \label{fig:nodal_diff_hour_5028}
\end{figure}

Next, we examine an illustrative summer hour. Figure~\ref{fig:nodal_diff_hour_5028} shows differences in nodal balances and absolute transmission flows during hour 5028, corresponding to 12:00 on Saturday, 28 July 2040. Electricity demand reaches 81\% of the annual peak load, which is mostly supplied by solar PV generation. Figure~\ref{fig:nodal_diff_hour_5028} shows pronounced differences in absolute transmission flows along east-west corridors across several parts of the network. Differences in nodal balances are predominantly negative, i.e. higher values in the Grid Expansion scenario, while a cluster of nodes in central Germany exhibits the opposite pattern.

\begin{figure}[pos=h]
    \centering
    \begin{subfigure}[b]{.35\textwidth}
        \centering
          \includegraphics[width=\linewidth]{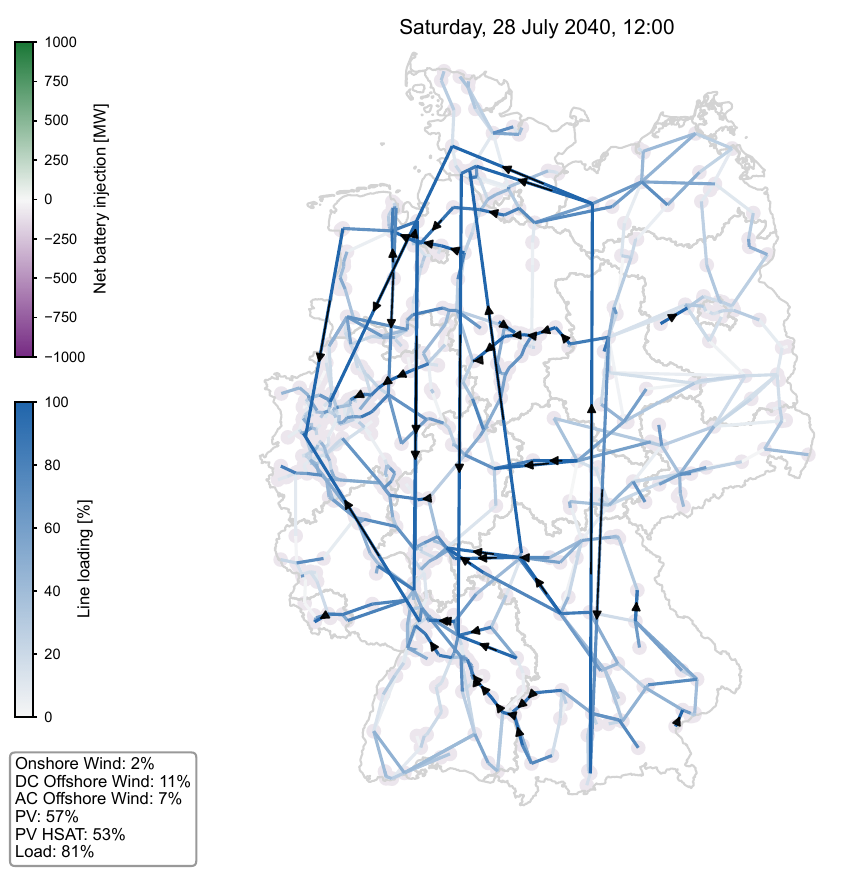}
          \caption{Grid Expansion}
          \label{fig:delta_battery_dispatch_5028_grid_expansion}
    \end{subfigure}
    \begin{subfigure}[b]{.35\textwidth}
        \centering
          \includegraphics[width=\linewidth]{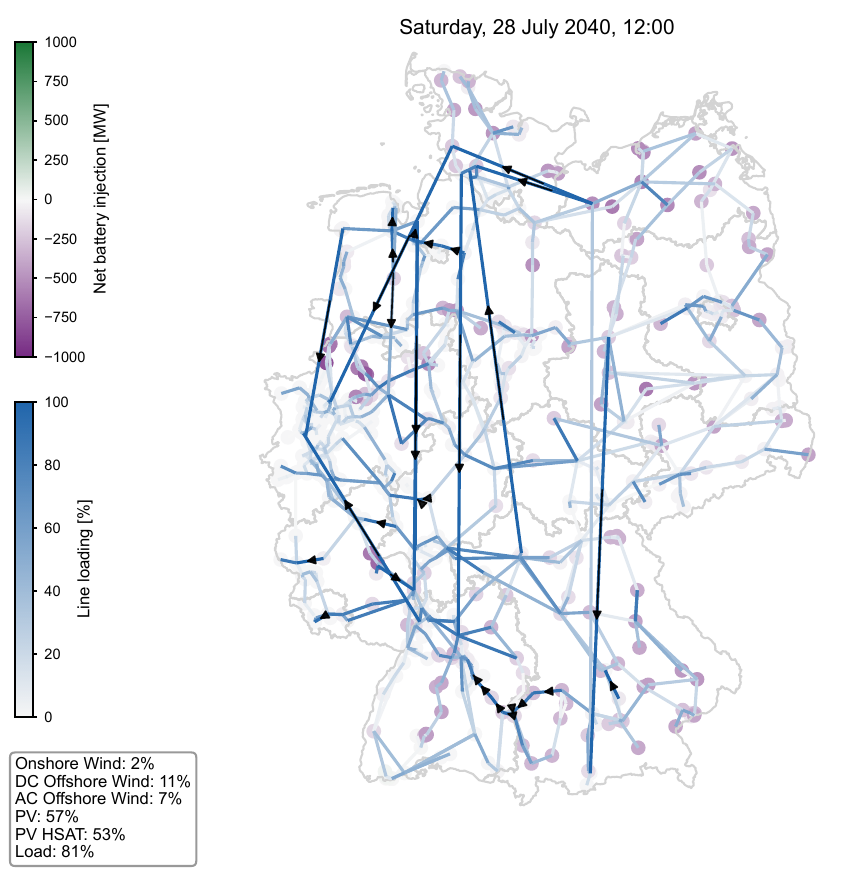}
          \caption{Battery Expansion}
          \label{fig:delta_battery_dispatch_5028_battery_expansion}
    \end{subfigure}
    \caption{Net battery injections and transmission line loading during hour 5028}
    \label{fig:delta_battery_dispatch_5028}
\end{figure}

Figure~\ref{fig:delta_battery_dispatch_5028} presents net battery injections and transmission-line loading during the same hour. In the Grid Expansion scenario, battery operation is highly synchronized across the country, with most batteries charging. Because battery capacity is distributed evenly among eligible connection points and the density of these points is higher in western Germany, the largest aggregate battery withdrawals occur in western regions. The direction of flows on highly utilized lines indicates substantial east-west electricity transport.

Transmission requirements are lower in the Battery Expansion scenario, and fewer corridors are loaded above 90\% of their usable capacity. Battery operation remains spatially coordinated but differs substantially from the uniformly distributed reference configuration. In particular, batteries in eastern and southern Germany charge, reducing the need to transport electricity across highly utilized east-west corridors.

The differences in nodal balances in central Germany cannot be explained entirely by changes in battery operation. Although battery charging differs between the scenarios, the magnitude of these differences is smaller than the corresponding change in nodal balances. We therefore additionally compare renewable curtailment and thermal generation.

Figure~\ref{fig:res_dump_5028} in \ref{appendix_add_results} shows lower renewable curtailment in the Battery Expansion scenario at several nodes in central Germany. In the Grid Expansion scenario, the surrounding transmission network is already highly utilized, making the integration of additional renewable generation infeasible without further congestion or network expansion. Optimized battery siting and dispatch enable a larger share of the available renewable generation to be integrated in the Battery Expansion scenario.

During hour 5028, lower renewable curtailment in the Battery Expansion scenario coincides with lower thermal generation, as shown in Figure~\ref{fig:thermal_output_5028} in \ref{appendix_add_results}. In the Grid Expansion scenario, thermal generation in western Germany contributes to serving regional demand while congestion limits additional electricity transport from central and eastern Germany. The simultaneous occurrence of thermal generation and battery charging reflects the intertemporal character of battery operation and suggests that stored electricity is retained for use in subsequent hours. In the Battery Expansion scenario, thermal generation is substantially lower during the analyzed hour. This example illustrates how optimized battery siting and dispatch can facilitate renewable integration while reducing the utilization of critical transmission corridors.

\subsubsection{Impact of electrolyzer flexibility}
In the following, we analyze how optimizing the dispatch, siting, and capacity expansion of electrolyzers affects nodal objective costs and individual cost components. As in the preceding analysis of battery storage flexibility, we additionally examine how electrolyzer flexibility affects the spatial distribution of transmission expansion requirements and system operation during selected hours.

\begin{figure}[pos=H]
  \centering 
  \includegraphics[width=0.8\linewidth]{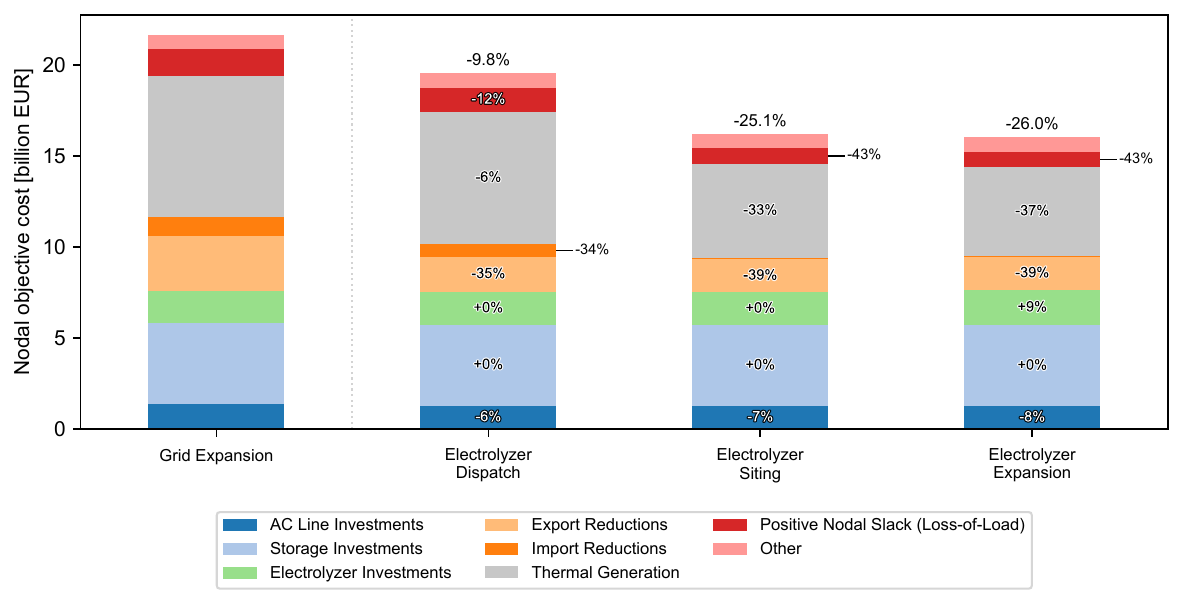}
  \caption{Comparison of nodal objective cost and relative changes in cost components in scenarios with electrolyzer flexibility}
  \label{fig:objective_costs_electrolyzer_scenarios}
\end{figure}

\paragraph{Nodal objective cost and invested capacities}
Figure~\ref{fig:objective_costs_electrolyzer_scenarios} compares nodal objective costs and their composition across the electrolyzer flexibility scenarios and the Grid Expansion scenario. The percentages above the bars indicate changes in nodal objective costs relative to the Grid Expansion scenario, while the percentages within individual cost components indicate changes in the corresponding cost component.

As with battery storage systems, optimizing electrolyzer dispatch substantially reduces nodal objective costs, in this case by 9.8\%. Allowing electrolyzer siting to vary yields a considerably larger reduction of 25.1\%, while endogenous electrolyzer capacity expansion increases the reduction to 26\%. Thus, optimized siting captures most of the cost-reduction potential associated with electrolyzer flexibility, while additional capacity expansion provides further, but comparatively small, savings.

In absolute terms, the largest cost reductions occur in thermal generation, and cross-border exchange reductions. The lower thermal generation costs coincide with reduced renewable curtailment, as shown in Table~\ref{tab:res_curtailment_electrolyzer_scenarios}. The Electrolyzer Expansion scenario therefore curtailment by approximately 54\% relative to the Grid Expansion scenario.

Electrolyzer flexibility also reduces transmission expansion requirements. Optimizing electrolyzer dispatch decreases expanded AC line volume to 27,497~GWkm, while optimized siting further decreases this volume to 27,112~GWkm. Allowing endogenous electrolyzer capacity expansion results in a reduction of 22\%. The Electrolyzer Expansion scenario requires 26,778~GWkm of expanded AC line volume, corresponding to annualized investment costs of 1.26~billion EUR.

\begin{table}[pos=H]
\small
\caption{Comparison of renewable energy curtailment in TWh in scenarios with electrolyzer flexibility}\label{tab:res_curtailment_electrolyzer_scenarios}
    \begin{tabularx}{0.8\textwidth}{c c c c}
    \toprule
     \makecell{Grid Expansion} & \makecell{Electrolyzer Dispatch} & \makecell{Electrolyzer Siting} & \makecell{Electrolyzer Expansion} \\
    \midrule
    65.78& 59.13 & 37,45 & 34.89 \\
    \bottomrule
  \end{tabularx}
\end{table}

Comparing the Electrolyzer Siting and Electrolyzer Expansion scenarios shows that optimized siting already captures most of the benefits associated with electrolyzer flexibility. Allowing total electrolyzer capacity to exceed the 35~GW obtained from the European optimization provides additional value by increasing the spatial flexibility with which the prescribed hydrogen demand can be met. This facilitates the integration of additional renewable generation and further reduces thermal generation. 

Compared with the corresponding battery flexibility scenarios, optimized electrolyzer siting result in larger reductions in nodal objective costs while optimized electrolyzer dispatch leads to smaller cost reduction. The additional savings in the siting scenario arise primarily from lower operating costs for thermal generation. The reductions in AC line investment costs are more similar across the two flexibility technologies. For both technologies, optimized dispatch already captures a substantial share of the available cost-reduction potential, while endogenous capacity expansion provides additional benefits.

\begin{figure}[pos=H]
    \centering
    \begin{subfigure}[b]{.35\textwidth}
        \centering
          \includegraphics[width=\linewidth]{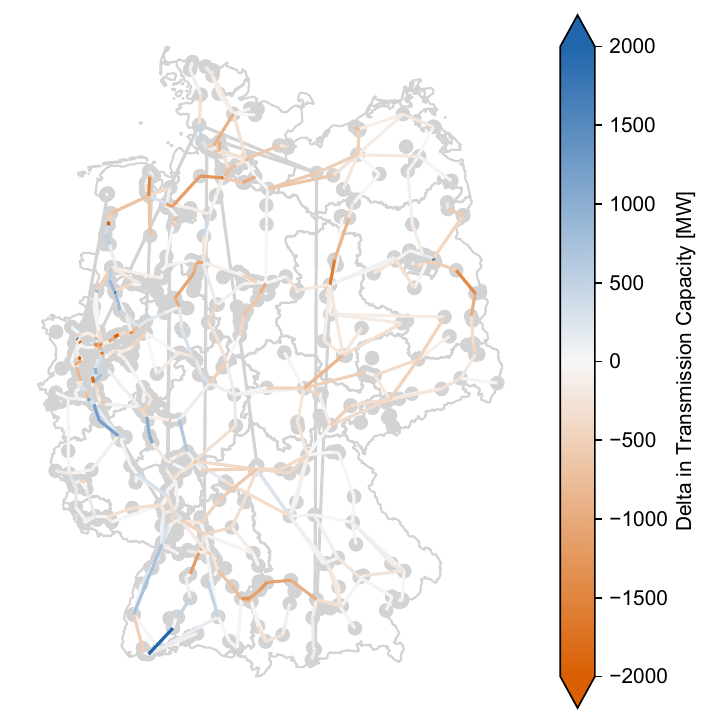}
          \caption{Difference in AC line capacities}
          \label{fig:impact_electrolyzers_nodal_grid_expansion}
    \end{subfigure}
    \begin{subfigure}[b]{.35\textwidth}
        \centering
          \includegraphics[width=\linewidth]{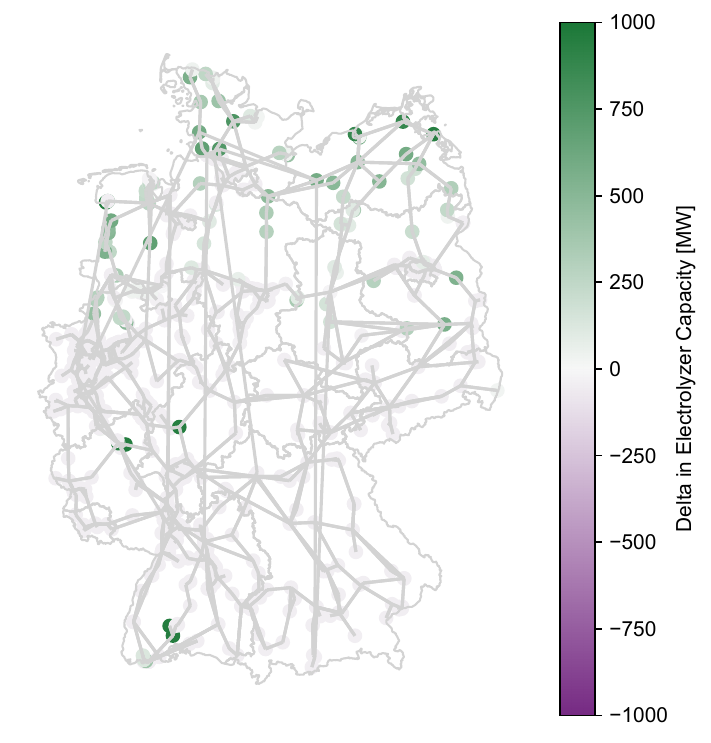}
          \caption{Difference in electrolyzer capacities}
          \label{fig:impact_electrolyzers_nodal_electrolyzer_expansion}
    \end{subfigure}
    \caption{Difference in nodal capacities between Grid Expansion scenario and Electrolyzer Expansion scenario}
    \label{fig:impact_electrolyzers_nodal_capacities}
\end{figure}

As shown in Figure~\ref{fig:impact_electrolyzers_nodal_electrolyzer_expansion}, optimizing electrolyzer siting shifts a substantial share of electrolyzer capacity from western and southern Germany toward northern regions. Only a few nodes in southwestern Germany exhibit notable increases in electrolyzer capacity. This spatial redistribution places flexible electricity demand closer to regions with high wind generation. 

Correspondingly, transmission expansion requirements decrease along several north-south corridors, as shown in Figure~\ref{fig:impact_electrolyzers_nodal_grid_expansion}. This spatial pattern indicates that electrolyzers can partially substitute for transmission reinforcement by consuming electricity closer to renewable generation centers. 

\paragraph{Implications for system operation}
To illustrate why optimized electrolyzer dispatch and siting alter the spatial distribution of electrolyzer and transmission capacities, we examine system operation during a selected hour. Hours associated with pronounced reductions in transmission requirements frequently exhibit similar system conditions: high offshore and onshore wind generation combined with comparatively low electricity demand. Because the resulting spatial patterns are similar across several hours, we restrict the detailed analysis to one illustrative hour.

Hour 3915 corresponds to 3:00 on Tuesday, 12 June 2040. During this hour, electricity demand is comparatively low and only corresponds to 61\% of the annual peak load. At the same time, electricity generation from wind power plants remains high. The combination of high wind generation and low electricity demand creates a need either to transport electricity from northern generation centers to other regions, consume it locally, or curtail renewable generation.

\begin{figure}[pos=h]
    \centering
    \includegraphics[width=0.35\linewidth]{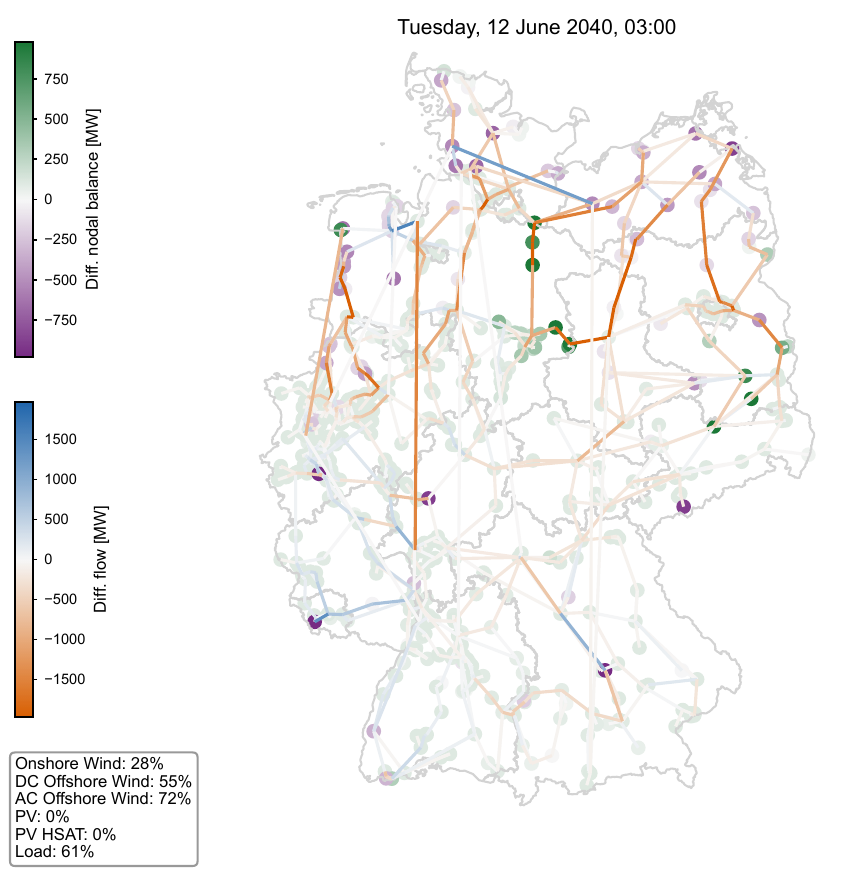}
    \caption{Differences in nodal balances and flows between Grid Expansion and ELectrolyzer Expansion scenarios at hour 3915}
    \label{fig:nodal_diff_hour_3915}
\end{figure}

Figure~\ref{fig:nodal_diff_hour_3915} shows differences in nodal balances and absolute transmission flows between the Grid Expansion and Electrolyzer Expansion scenarios. Differences are calculated as the Electrolyzer Expansion result minus the Grid Expansion result. Positive values therefore indicate higher values in the Electrolyzer Expansion scenario, whereas negative values indicate higher values in the Grid Expansion scenario. Differences in absolute transmission flows are calculated as the absolute flow in the Electrolyzer Expansion scenario minus the absolute flow in the Grid Expansion scenario.

As illustrated in Figure~\ref{fig:nodal_diff_hour_3915}, nodal balances decrease at many northern nodes in the Electrolyzer Expansion scenario. These lower balances reflect greater local electricity consumption, primarily by electrolyzers located closer to northern wind generation. By contrast, nodal balances increase across several other parts of Germany, apart from individual nodes at the national borders. The adjusted spatial distribution of net injections and withdrawals reduces absolute transmission flows on numerous north-south corridors, particularly in northern Germany. Several of these corridors also require substantially more transmission expansion in the Grid Expansion scenario.

\begin{figure}[pos=H]
    \centering
    \begin{subfigure}[b]{.35\textwidth}
        \centering
          \includegraphics[width=\linewidth]{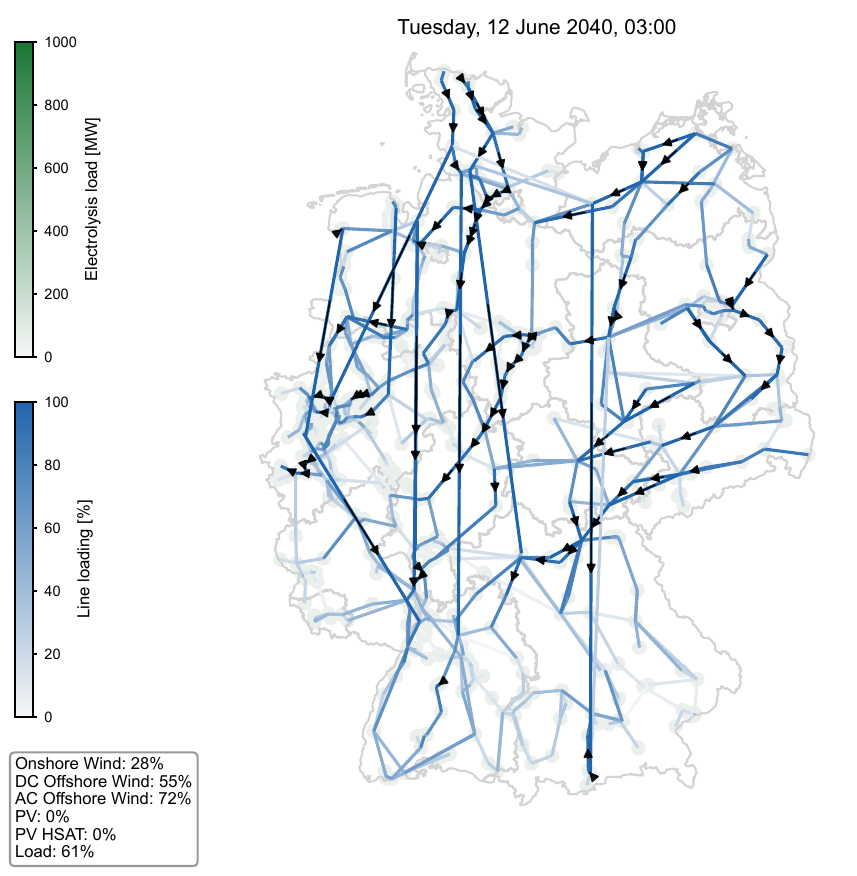}
          \caption{Grid Expansion}
          \label{fig:delta_electrolyzer_dispatch_3915_grid_expansion}
    \end{subfigure}
    \begin{subfigure}[b]{.35\textwidth}
        \centering
          \includegraphics[width=\linewidth]{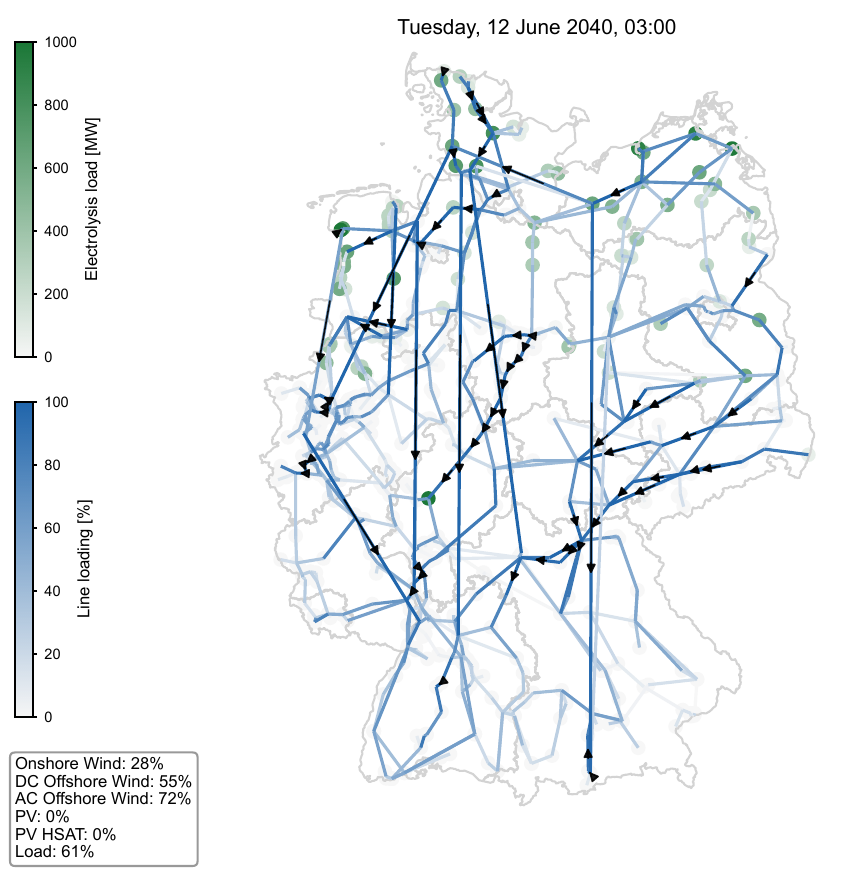}
          \caption{Electrolyzer Expansion}
          \label{fig:delta_electrolyzer_dispatch_3915_electrolyzer_expansion}
    \end{subfigure}
    \caption{Electrolyzer load and transmission line loading during hour 3915}
    \label{fig:delta_electrolyzer_dispatch_3915}
\end{figure}

Figure~\ref{fig:delta_electrolyzer_dispatch_3915} compares electrolyzer electricity consumption and transmission-line loading during hour 3915. Line loading is expressed relative to the usable transmission capacity after accounting for the security margin. Black arrows indicate the flow direction on lines loaded above 90\% of their usable capacity. 

In the Grid Expansion scenario, electrolyzers operate at locations distributed evenly among the eligible connection points. Despite the comparatively low electricity demand during this hour, numerous north-south corridors are highly utilized. Particularly high line loading occurs in northern Germany, where large wind generation must be transported toward electrolyzers and other electricity consumers located farther south and west.

In the Electrolyzer Expansion scenario, a larger share of electrolyzer electricity consumption is located in northern Germany, closer to offshore and onshore wind generation. This spatial redistribution reduces the need to transport electricity over long distances and lowers the loading of several northern and north-south transmission corridors. The reduced number of lines loaded above 90\% illustrates how optimized electrolyzer siting can relieve transmission congestion during periods of high wind generation.

Changes in electrolyzer electricity consumption do not fully explain the nodal balance differences at all northern nodes. Some nodes exhibit higher nodal balances in the Electrolyzer Expansion scenario despite also supplying additional electricity to electrolyzers. This indicates that differences in electricity generation must contribute to the observed changes. 

Figure~\ref{fig:res_dump_3915_grid_expansion} in \ref{appendix_add_results} shows substantial renewable curtailment in the Grid Expansion scenario. Because several transmission corridors are highly utilized, part of the available offshore and onshore wind generation cannot be transported to electricity consumers in western and southern Germany without causing additional congestion. At the same time, thermal generation is used in western Germany, beyond several of the congested corridors, as shown in Figure~\ref{fig:thermal_output_3915_grid_expansion}. Renewable curtailment and thermal generation are lower in the Electrolyzer Expansion scenario. Figure~\ref{fig:res_dump_3915_electrolyzer_expansion} shows that the optimized location and operation of electrolyzers enable a larger share of the available wind generation to be consumed close to its production sites. This reduces the loading of critical transmission corridors and allows additional renewable generation to be integrated. Correspondingly, Figure~\ref{fig:thermal_output_3915_electrolyzer_expansion} shows lower thermal generation, particularly in western Germany. 

\subsubsection{Grid, Battery, and Electrolyzer Expansion scenario}
\begin{figure}[pos=H]
  \centering 
  \includegraphics[width=0.8\linewidth]{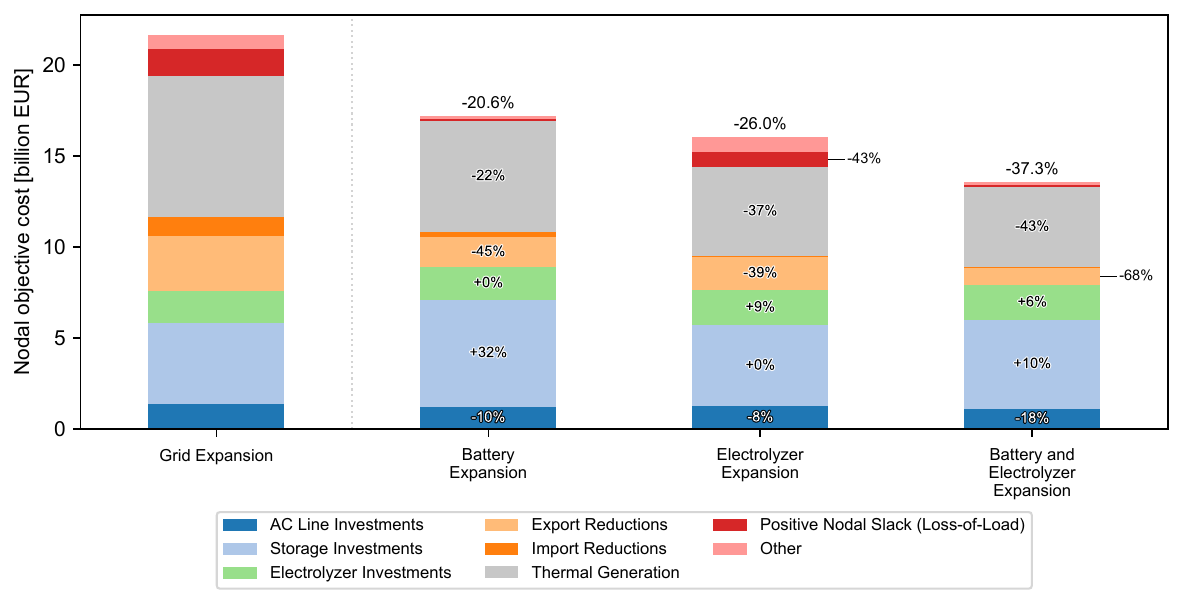}
  \caption{Comparison of nodal objective cost and relative changes in cost components in scenario with battery and electrolyzer flexibility}
  \label{fig:objective_costs_all_expansion_scenarios}
\end{figure}

After assessing battery storage systems and electrolyzers separately, we examine how the two flexibility technologies interact when their dispatch, siting, and capacity expansion are optimized jointly. Figure~\ref{fig:objective_costs_all_expansion_scenarios} compares nodal objective costs and changes in individual cost components across the Battery Expansion, Electrolyzer Expansion, and Joint Battery and Electrolyzer Expansion scenarios. The Battery Expansion and Electrolyzer Expansion scenarios are included to facilitate comparison; their individual results were discussed in the preceding subsections.

Jointly optimizing battery storage systems and electrolyzers yields the largest reduction in nodal objective costs among all scenarios. Relative to the Grid Expansion scenario, nodal objective costs decrease by 37.3\%. This reduction is 16.7 percentage points larger than in the Battery Expansion scenario and 11.3 percentage points larger than in the Electrolyzer Expansion scenario.

The joint optimization also substantially changes the investment portfolio. The resulting system includes 24,005~GWkm of additional AC line volume, 123.7~GW of battery storage capacity, and 37.2~GW of electrolyzer capacity. These results indicate that additional investment in both flexibility technologies can substitute for part of the required transmission expansion.

Joint optimization also reduces operating costs. Thermal generation costs decrease by 43\%, while penalties associated with export and import reductions decrease by 68\% and 100\%, respectively. Renewable curtailment falls to 20.2~TWh. The combined use of battery storage systems and electrolyzers therefore facilitates renewable integration while reducing thermal generation and deviations from the cross-border exchange reference profiles. 

The joint scenario combines the distinct operational functions of the two flexibility technologies. Electrolyzers provide flexible electricity demand and can absorb renewable generation close to its production sites, particularly in northern Germany. Battery storage systems additionally shift electricity between hours and supply electricity closer to demand centers during periods of high demand or limited renewable generation. The lower nodal objective costs and transmission expansion requirements in the joint scenario indicate that these functions are complementary at the system level.

At the same time, the capacity results indicate partial substitution in the optimal technology mix. Compared with the Electrolyzer Expansion scenario, electrolyzer capacity decreases by 2\% when battery expansion is also optimized. This indicates that part of the flexibility otherwise provided by electrolyzers can be supplied by battery storage systems. On the other side, compared with the Battery Expansion scenario, battery capacity decreases by 17\% when electrolyzer expansion is jointly optimized, which is also pointing towards this substitutional effect. However, the interaction should not be characterized as purely substitutive because jointly optimizing both technologies yields lower nodal objective costs and lower transmission expansion requirements than optimizing either technology separately.

\begin{figure}[pos=h]
    \centering
    \begin{subfigure}[b]{.3\textwidth}
        \centering
          \includegraphics[width=\linewidth]{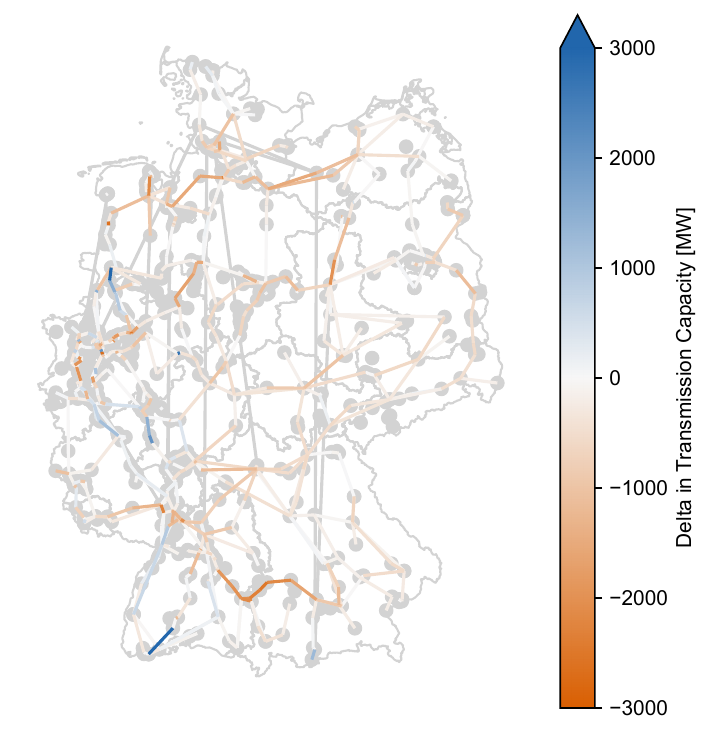}
          \caption{Difference in AC line capacities}
          \label{fig:impact_all_flex_nodal_grid_expansion}
    \end{subfigure}
    \begin{subfigure}[b]{.3\textwidth}
        \centering
          \includegraphics[width=\linewidth]{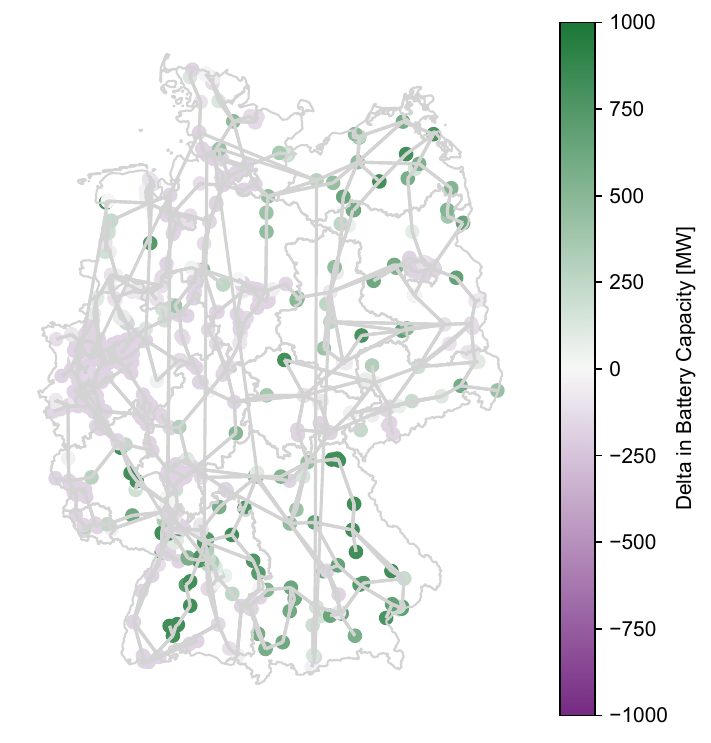}
          \caption{Difference in battery capacities}
          \label{fig:impact_all_flex_nodal_storage_expansion}
    \end{subfigure}
    \begin{subfigure}[b]{.3\textwidth}
    \centering
      \includegraphics[width=\linewidth]{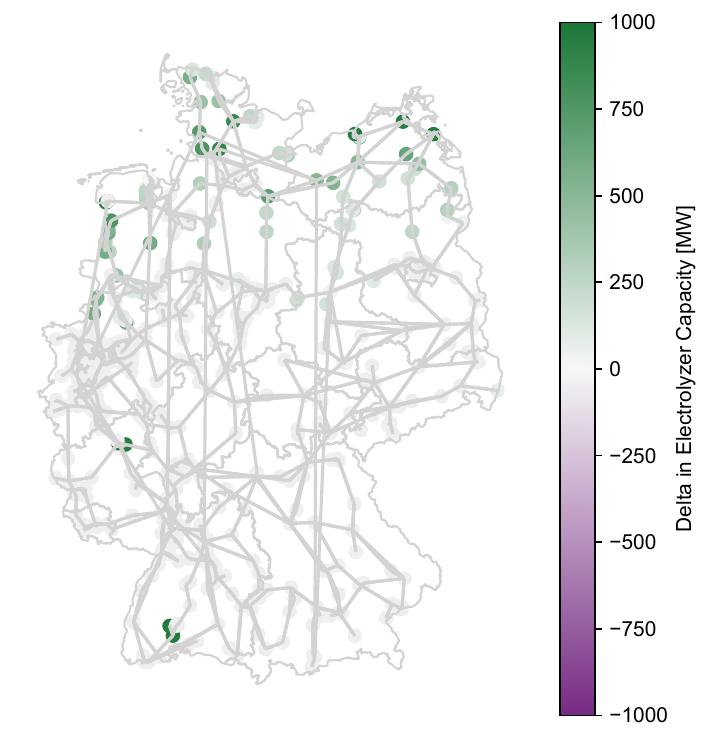}
      \caption{Difference in electrolyzer capacities}
      \label{fig:impact_all_flex_nodal_electrolyzer_expansion}
    \end{subfigure}
    \caption{Difference in nodal capacities between Grid Expansion scenario and Battery and Electrolyzer Expansion scenario}
    \label{fig:impact_all_flex_nodal_capacities}
\end{figure}

Finally, Figure~\ref{fig:impact_all_flex_nodal_capacities} shows the spatial differences in AC line, battery storage, and electrolyzer capacities between the Grid Expansion and Joint Battery and Electrolyzer Expansion scenarios. Differences are calculated as the joint-scenario result minus the Grid Expansion result. The spatial patterns illustrate how the two technologies provide complementary forms of flexibility. Electrolyzers concentrated primarily in northern Germany primarily reduce the need to transport renewable electricity away from northern generation centers, while batteries support temporal balancing and reduce electricity transport toward demand centers along several east-west corridors. Their joint optimization therefore yields greater reductions in nodal objective costs and transmission expansion requirements than either flexibility option individually.

\section{Conclusion}\label{sec:conclusion}
This study investigated how the dispatch, siting, and capacity expansion of battery storage systems and electrolyzers affect transmission expansion requirements in Germany in the year 2040. To distinguish among these sources of flexibility, we developed a structured scenario framework that progressively expands the set of decisions optimized within a nodal capacity expansion problem of the German energy system. Solving the resulting large-scale optimization problem efficiently has been enabled by applying stabilized Benders decomposition. The presented results include optimal expansion plans at nodal resolution, while considering system operation at hourly resolution. They therefore provide policy-relevant insights in future energy system development pathways, which go beyond findings of previous studies.

\paragraph{Main findings}
 
The scenario analysis provides five main insights. First, battery storage systems and electrolyzers can substantially reduce nodal objective costs. Compared to an inflexible benchmark, the largest reduction of 37.3\% is achieved when both technologies are optimized jointly, compared with reductions of 20.6\% in the Battery Expansion scenario and 26\% in the Electrolyzer Expansion scenario. Second, both technologies can partially substitute for transmission expansion on a supra-regional scale. In the joint expansion scenario, annualized AC line investment costs decrease by 18\% relative to the Grid Expansion scenario. The remaining AC line expansion amounts to 24,005~GWkm, corresponding to annualized investment costs of 1.1~billion EUR. Third, both flexibility technologies facilitate the integration of renewable electricity and thereby reduce renewable curtailment and reliance on thermal generation.

Fourth, the spatial allocation of flexible technologies is central to realizing these benefits. Optimizing battery siting shifts capacity to the eastern part of Germany, reducing transmission requirements along several east-west corridors. Optimized electrolyzer siting concentrates flexible electricity demand closer to wind generation in northern Germany, thereby reducing north-south transmission requirements. Additional capacity expansion provides further benefits, particularly for battery storage systems, whereas optimized siting already captures a large share of the cost-reduction potential of electrolyzers.

Finally, battery storage systems and electrolyzers exhibit both substitution and complementarity effects. When optimized jointly, the required capacities of the individual technologies differ from those obtained when each technology is optimized separately, indicating partial substitution in the optimal investment portfolio. Nevertheless, the joint scenario yields the lowest system costs, transmission expansion requirements, renewable curtailment, and thermal generation among all scenarios. The latter result demonstrates that the technologies provide distinct but complementary forms of flexibility and underline the importance of integrated investment and operational planning.

\paragraph{Limitations and future research}

Several limitations provide directions for future research. Most importantly, the analysis optimizes the electricity sector with exogenous links (e.g. natural gas prices, electrolyzer capacity) to the  hydrogen and natural-gas sector. Endogenously optimizing a sector-coupled system could alter both the optimal electrolyzer capacities and their spatial distribution. Extending the analysis to an integrated electricity-hydrogen network model is therefore an important next step.

The representation of transmission expansion can also be improved. Candidate AC reinforcements are modeled as continuous capacity additions in existing corridors. While this would require a mixed-integer optimization, future work could represent individual transmission investments as discrete decisions and account explicitly for the effects of newly constructed circuits on network reactances and power flow distribution. Finally, the two-step modeling approach permits reductions in the cross-border exchange reference profiles but does not fully re-optimize cross-border power flows in response to internal German network conditions. Including simplified nodal representations of neighboring countries would enable cross-border exchanges and domestic grid expansion to be optimized more consistently.

The results show that policies influencing the location and operation of battery storage systems and electrolyzers can materially affect long-term grid expansion requirements, highlighting the importance of aligning investment incentives across transmission and flexibility technologies to realize system-wide cost savings. The modeling framework and decomposition approach developed in this study provide a basis for extending this analysis to alternative policy assumptions, technology costs, and future energy system configurations.

\printcredits

\section*{Data availability}
Code for input data preparation, input data and results data sets are available at https://doi.org/10.5281/zenodo.25684023. Code of the modeling framework will be published in the upcoming months. 

\bibliographystyle{cas-model2-names}

\bibliography{10_literature}

\appendix
\newpage

\renewcommand{\thesection}{Appendix \Alph{section}}

\section{Additional result figures}\label{appendix_add_results}

\begin{figure}[pos=H]
    \centering
    \begin{subfigure}[b]{.35\textwidth}
        \centering
          \includegraphics[width=\linewidth]{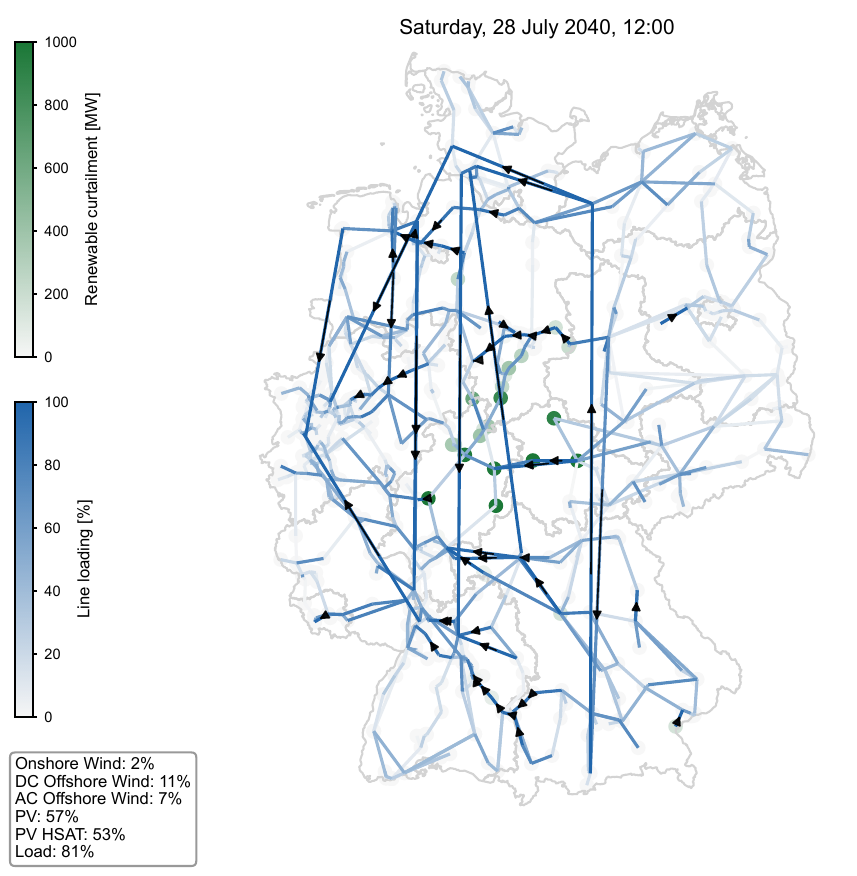}
          \caption{Grid Expansion}
          \label{fig:res_dump_5028_grid_expansion}
    \end{subfigure}
    \begin{subfigure}[b]{.35\textwidth}
        \centering
          \includegraphics[width=\linewidth]{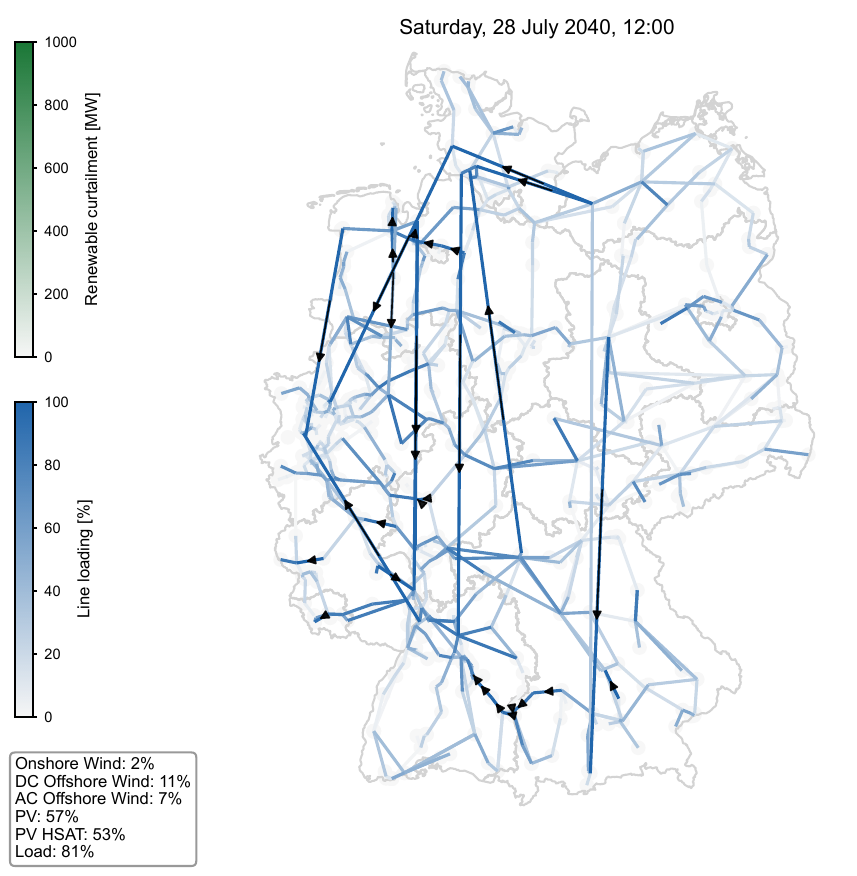}
          \caption{Battery Expansion}
          \label{fig:res_dump_5028_battery_expansion}
    \end{subfigure}
    \caption{Renewable curtailment and transmission line loading during hour 5028}
    \label{fig:res_dump_5028}
\end{figure}

\begin{figure}[pos=h]
    \centering
    \begin{subfigure}[b]{.35\textwidth}
        \centering
          \includegraphics[width=\linewidth]{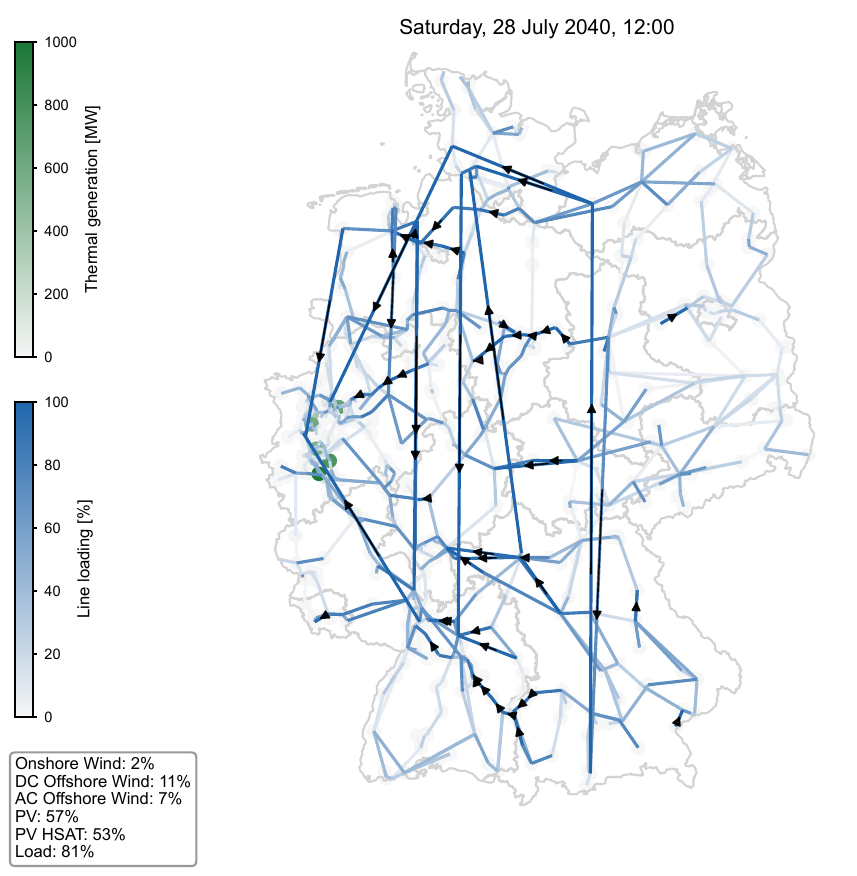}
          \caption{Grid Expansion}
          \label{fig:thermal_output_5028_grid_expansion}
    \end{subfigure}
    \begin{subfigure}[b]{.35\textwidth}
        \centering
          \includegraphics[width=\linewidth]{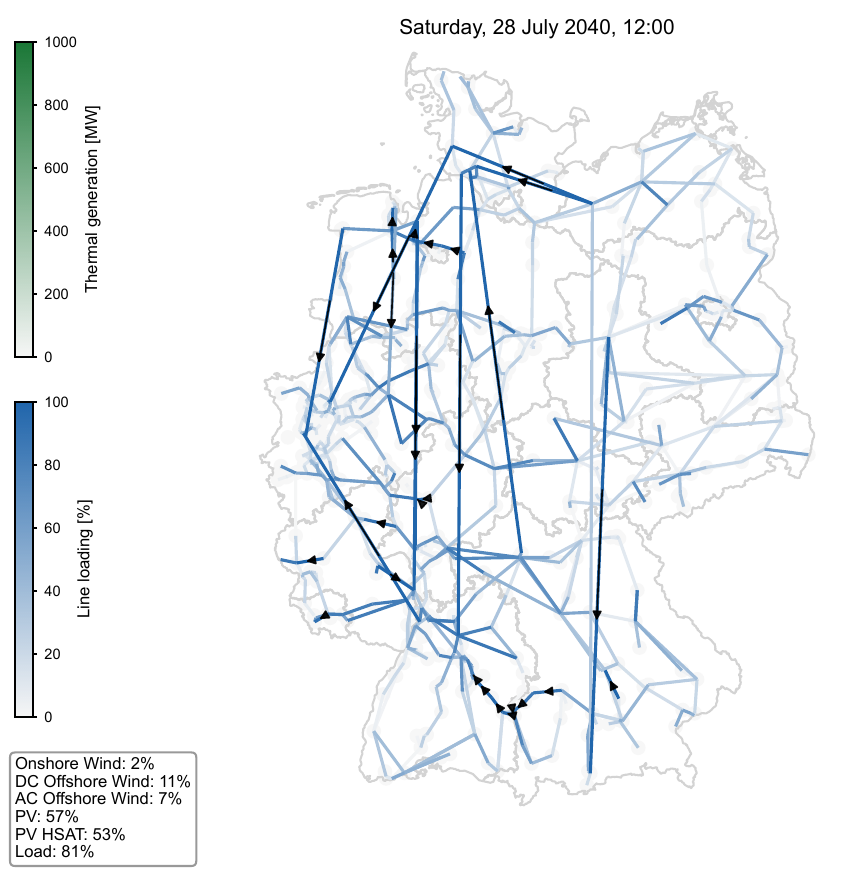}
          \caption{Battery Expansion}
          \label{fig:thermal_output_5028_battery_expansion}
    \end{subfigure}
    \caption{Thermal generation and transmission line loading during hour 5028}
    \label{fig:thermal_output_5028}
\end{figure}

\begin{figure}[pos=H]
    \centering
    \begin{subfigure}[b]{.35\textwidth}
        \centering
          \includegraphics[width=\linewidth]{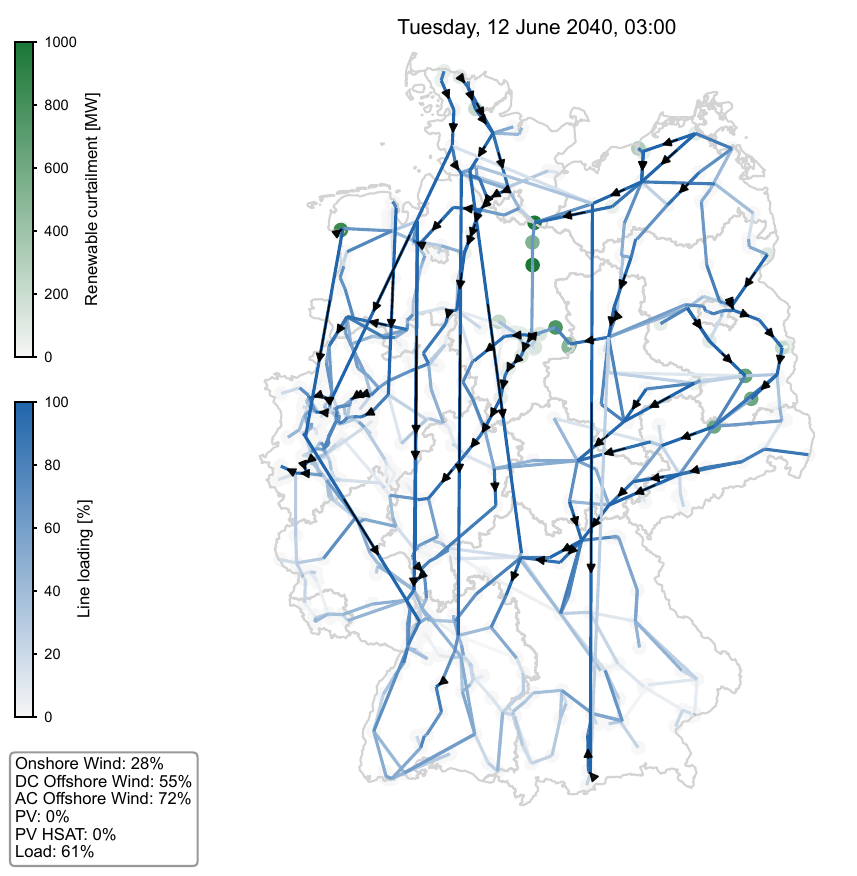}
          \caption{Grid Expansion}
          \label{fig:res_dump_3915_grid_expansion}
    \end{subfigure}
    \begin{subfigure}[b]{.35\textwidth}
        \centering
          \includegraphics[width=\linewidth]{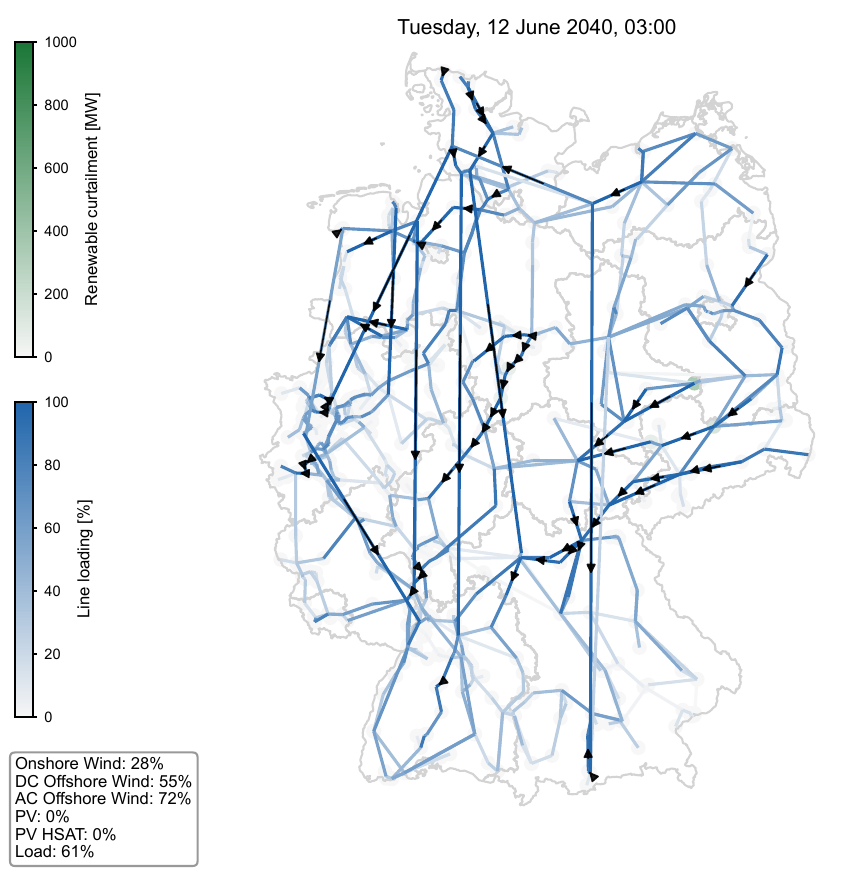}
          \caption{Electrolyzer Expansion}
          \label{fig:res_dump_3915_electrolyzer_expansion}
    \end{subfigure}
    \caption{Renewable curtailment and transmission line loading during hour 3915}
    \label{fig:res_dump_3915}
\end{figure}

\begin{figure}[pos=h]
    \centering
    \begin{subfigure}[b]{.35\textwidth}
        \centering
          \includegraphics[width=\linewidth]{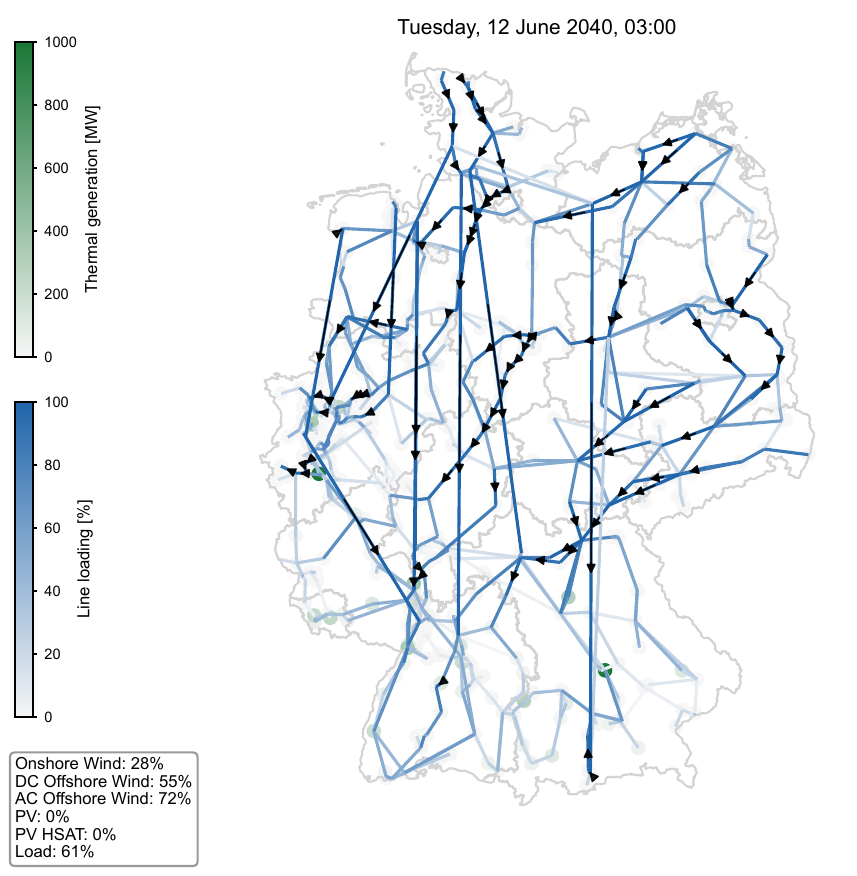}
          \caption{Grid Expansion}
          \label{fig:thermal_output_3915_grid_expansion}
    \end{subfigure}
    \begin{subfigure}[b]{.35\textwidth}
        \centering
          \includegraphics[width=\linewidth]{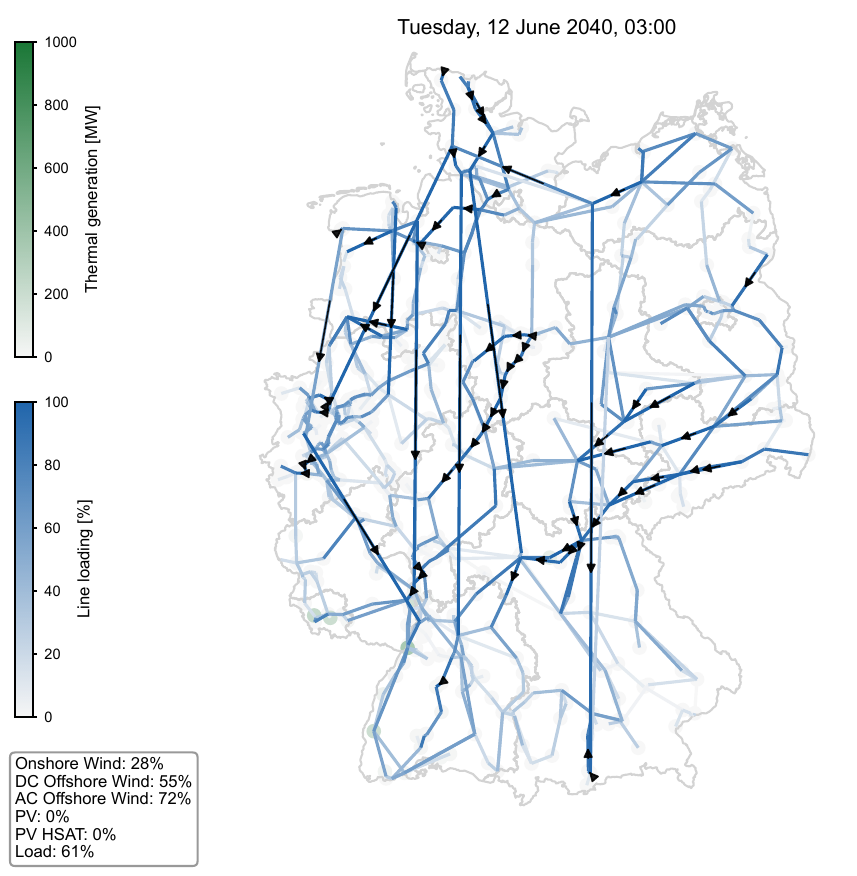}
          \caption{Electrolyzer Expansion}
          \label{fig:thermal_output_3915_electrolyzer_expansion}
    \end{subfigure}
    \caption{Thermal generation and transmission line loading during hour 3915}
    \label{fig:thermal_output_3915}
\end{figure}

\section{Technical implementation of stabilized Benders decomposition} \label{sec:appendix_benders}
All problem instances are solved on a server equipped with two Intel(R) Xeon(R) Gold 6448H Processors with 64 double-threaded computing cores and 2 TB of memory. All scripts are implemented in Python 3.13. All problem instances are solved using the commercial solver Gurobi (version 12.0.3) via its \textit{gurobipy} interface. We solve the monolithic problem, the stabilized master problem and all sub problems with Gurobi's Barrier algorithm. As the performance gains of the algorithm are known to decrease with an increasing number of additional threads, we set the number of computing threads to 16 when solving the monolithic problems and the stabilized master problem (\cite{Koch2012}). To take advantage of Barrier's parallelism, we set the number of threads to 3 when solving Benders subproblems. We solve the unstabilized master problem using Gurobi's deterministic concurrent optimizer, which concurrently solves the problem with Primal and Dual Simplex algorithms and can be more efficient than the Barrier algorithm due to its warm start capabilities.

Applying Benders decomposition to large‑scale optimization problems can reduce computation time and memory requirements compared to solving the monolithic formulation, since only smaller optimization problems must be handled. A common way to accelerate the algorithm is to solve all subproblems in parallel. In our case, solving 52 subproblems with 3 threads each would require 156 threads, which is more than what is available on our hardware. We therefore solve the subproblems asynchronously. We set Gurobi's Barrier convergence tolerance to $10^{-4}$ to and turn off Crossover to reduce runtimes of the master and sub problems. Algorithm \ref{alg:benders_lbm} describes the implemented Benders decomposition. 

\begin{algorithm}[H]
\caption{Benders decomposition with level-bundle stabilization}
\label{alg:benders_lbm}
\begin{algorithmic}[1]

\State Choose $y^{\mathrm{ref},0}$, $\varepsilon=10^{-2}$, $K_{\max}=100$,
         $T_{\max}=86{,}400\,\mathrm{s}$, $\alpha=0.5$, $\eta=30$, $UB=1{,}000{,}000{,}000$

\State Set $k\gets0$, $LB\gets0$, $y^{\mathrm{ref}}\gets y^{\mathrm{ref},0}$,
       $\texttt{refUpdated}\gets\mathrm{true}$

\While{$k<K_{\max}$ and $t<T_{\max}$}
    \State $k\gets k+1$
    \If{$(UB-LB)/UB\leq\varepsilon$}
        \State \textbf{break}
    \EndIf

    \State $L^k\gets LB+\alpha(UB-LB)$
    \State Set the level constraint of $\mathrm{MP}^{\mathrm{stab}}$ to
           $c_y^{\mathsf T}y+\sum_{q\in\mathcal Q}\Theta_q\leq L^k$
    \If{$k=1$ or $\texttt{refUpdated}$}
        \State Set the objective of $\mathrm{MP}^{\mathrm{stab}}$ to
               $\frac{1}{2}\lVert y-y^{\mathrm{ref}}\rVert_2^2$
    \EndIf

    \State Solve $\mathrm{MP}^{\mathrm{stab}}$
    \If{$\mathrm{MP}^{\mathrm{stab}}$ is infeasible}
        \State $LB\gets L^k$
        \State \textbf{continue}
    \ElsIf{$\mathrm{MP}^{\mathrm{stab}}$ encounters numerical difficulties}
        \State $\texttt{skip}\gets\mathrm{true}$
    \Else
        \State $\texttt{skip}\gets\mathrm{false}$
    \EndIf

    \State Solve $\mathrm{MP}$ and set $LB\gets z_{\mathrm{MP}}^k$
    \If{$\texttt{skip}$}
        \State $y^k\gets y(\mathrm{MP})$
    \Else
        \State $y^k\gets y(\mathrm{MP}^{\mathrm{stab}})$
    \EndIf

    \State Record the binding status of the current cuts in $\mathrm{MP}$
    \If{$k\geq\eta$}
        \State Remove cuts nonbinding for $\eta$ consecutive iterations
    \EndIf
    \ForAll{$q\in\mathcal Q$}
        \State Solve $\mathrm{SP}_{q}(y^k)$ and add the resulting cut
               to $\mathrm{MP}^{\mathrm{stab}}$ and $\mathrm{MP}$
    \EndFor
    \State $UB^{k}\gets c_y^{\mathsf T}y^k +\sum_{q\in\mathcal Q}Q_q(y^k)$
    \If{$UB^{k}<UB$}
        \State $UB\gets UB^{k}$,
               $y^{\mathrm{ref}}\gets y^k$,
               $\texttt{refUpdated}\gets\mathrm{true}$
    \Else
        \State $\texttt{refUpdated}\gets\mathrm{false}$
    \EndIf
    \State Update $\alpha$
\EndWhile
\end{algorithmic}
\end{algorithm}

\section{Preparation of input data}\label{appendix_data_prep}
Optimizing the expansion of energy systems for a specific target year requires different types of input data. First, if not optimizing a system from scratch, it requires the capacities of all technologies considered already installed at the beginning of the target year. Secondly, it requires knowledge of the maximum installable capacities of all technologies, which are often site-dependent and therefore need to be available in the desired geospatial resolution. Thirdly, to optimize the operating state of the energy system throughout the target year, it requires the time series of the energy demand, which needs to be served at every hour, as well as the availability time series of renewable generation units, i.e. capacity factors, and the time series of natural inflow to hydro storage systems, in case there is any.

We focus our analysis on the German energy system, including a nodal representation of the transmission grid and all connected assets. To embed the German nodal optimization in the European context, we optimize Germany's power exchanges with neighboring countries on a bidding-zone level without considering country-internal transmission restrictions. Therefore, we prepare and link two different data sets, one of the European energy system, with a geospatial granularity of the European bidding zones, and one of the German energy system with a higher geospatial granularity explicitly modeling all transmission grid busses and branches.

The input data sets are defined using the open-source energy system optimization tool PyPSA-Eur (\cite{PyPSAEur}). The PyPSA-Eur data sets for our analysis were built in January 2026, using version 2025.07.0 of PyPSA-Eur for the target year 2040. The resulting data sets have been enriched with grid data from Open-Street Maps (OSM) (\cite{osm}) and energy demand and scenario assumptions from the Ten-Year-Network-Development-Plan (TYNDP) 2024, published by the European transmission system operators (\cite{entsoe2024}). In the following, we describe in detail how we processed data from the different sources and how these complement each other.

\subsection{Transmission grid}\label{subsec:prep_grid_data}
The data preparation tool chain of PyPSA-Eur tool can be used to build a transmission grid model based on publicly available data from OSM. However, PyPSA-Eur maps the transmission grid to a single voltage level and therefore does not explicitly represent power transformers. To facilitate nodal transmission expansion planning in Germany while accounting for all relevant grid elements and their associated expansion costs, we construct a transmission grid model directly from the underlying OSM data. This representation preserves multiple voltage levels and explicitly includes AC lines, DC lines, and power transformers. Compared with the PyPSA-Eur grid representation, where every substation only includes a single bus of a single voltage level, these adjustments increase the number of German network buses from 634 to 794. 

To define the nodal German grid model, the OSM grid data need to be filtered based on their national attribution, which can be done via the bus identifiers. Cross-border power exchange capacities can then be calculated based on the capacities of all branches connecting German with non-German busses. Both processes rely on the correct national attribution of the busses. However, some OSM busses located close to the German borders are incorrectly assigned, which is targeted by the following preprocessing steps.
Two OSM-buses with the identifiers way/89176956‑220 and DE164‑220 are removed from the German grid model, as these are geographically located within Luxembourg but assigned to Germany without being connected to the core network. The national attribution and coordinates of a bus in the Swiss border region, representing the Laufenburg substation, are updated, as it is wrongly assigned to Switzerland despite being connected to many AC lines reaching far beyond the German border. The national attribution and coordinates of five buses at the German–Danish border are updated (DK15‑380, DK16‑380, DK16‑400, \newline way/301158539‑380 and way/301158539‑400), which are misattributed to Denmark as they are located close to the border.    

The OSM grid data do not include any future grid expansion projects and therefore reflect the expansion state of the German transmission grid of 2025. As our analysis focuses only on AC grid expansion, we already add some of the large-scale DC transmission lines to the existing grid model, which have been proposed in the last National Grid Development plan (NDP) and are already at an advanced planning stage (\cite{50HertzTransmissionGmbHAmprionGmbHTransnetBWGmbH2023}). Adding these large-scale DC expansion projects shall ensure model feasibility by introducing large transmission capacities in the Northern-Southern corridors, which are crucial to overcome the large distances between regions of high electricity demand and offshore wind generation in Germany. 

When modeling expansion of AC lines and power transformers of the transmission grid, we allow the model to invest in new transmission capacity in every existing corridor. We furthermore assume that in the future only 380 kV lines with admissible currents of 4 kA will be built and that new power transformers will have a transmission capacity of 2,000 MW. Cost assumptions are based on the cost assumptions of the NDP 2023 (\cite{Cost_50HertzTransmissionGmbHAmprionGmbHTransnetBWGmbH2023}). 

We use the adjusted OSM grid data to construct the spatially aggregated European network representation through the clustering procedures implemented in PyPSA-Eur. Building both network representations from the same underlying transmission data ensures consistency between the cross-border capacities represented in the European zonal model and the German nodal model.

\subsection{Generation, storage and electrolyzer capacities}\label{subsec:prep_technology_data}
The German transmission grid is combined with PyPSA-Eur data on existing and maximum installable technology capacities, and renewable capacity factors at each bus. The datasets are linked using the OSM-based bus identifiers that are also used in PyPSA-Eur. 

In the PyPSA-Eur data sets, all generation units hold the attributes $p_{nom}$ and $p_{nom, max}$, which we use for the identification of capacities installed up to 2025, and the maximum installable capacities at the specific bus. Gas-fired generation units show a maximum capacity of infinity. To increase the numeric stability of our optimization models, we manually define upper limits for these capacities and set their maximum capacity to the sum of the currently installed capacity listed in attribute $p_{nom}$ plus an additional 1,000 MW. 
Another PyPSA-Eur data processing step consists in updating the marginal costs of gas-fired power plants to include the cost of generated  CO$_2$. Based on the cost assumptions of the National Trends scenario of the ENTSO-E Ten-Year Network Development Plan (TYNDP) 2024 for the target year 2040 (\cite{entsoe2024}), we use a  CO$_2$ price of 147 EUR/tCO$_2$ and an emission factor of natural gas of 0.2052 t CO$_2$/MWh to calculate additional cost of 30.1644 EUR/MWh. In line with Germany's coal-exit targeted in 2038, we delete all remaining coal and lignite power plants from the data set.

When assigning offshore wind capacities to onshore buses, PyPSA-Eur follows the idea that all offshore wind farms will be connected to the geographically closest bus. This may cause large numbers of offshore capacities being assigned to single onshore busses of a grid model, which can easily result in heavy congestion on the connected branches. This effect can be observed for the Northern Sea region of Germany, where all offshore capacities are assigned to a single bus.
To address this issue, we redistribute both existing AC‑connected offshore capacities and AC expansion potentials among multiple busses. As the AC-connected offshore capacities remain relatively small, we simply distribute them among all busses close to the coastline, dividing total capacities proportionally to the sum of the outgoing line capacity of every bus. The same approach is applied in the Baltic Sea for DC‑connected offshore wind capacities. In the Northern Sea, the expansion potential of DC-connected offshore wind farms is much larger. Therefore, we do not only consider coastal nodes as onshore grid connection points but consider their planned onshore connection points based on publicly available data. The basis for this assignment builds the NDP 2023 (\cite{50HertzTransmissionGmbHAmprionGmbHTransnetBWGmbH2023}). Based on the NDP, we firstly extract the coordinates of planned onshore connection points. Given these coordinates, we secondly select the buses of our grid model closest to these locations. Thirdly, we distribute offshore expansion potentials proportionally among these buses, based on their outgoing onshore transmission capacities. In a last step, we also reassign existing offshore wind capacities to their onshore nodes according to the NDP. 
Following this set-up, only nodes with current or NDP‑planned offshore connections are considered for offshore capacities. This prevents artificial allocation to coastal nodes with insufficient onshore transmission infrastructure. However, it should be noted that the allocation is still performed via an automated procedure, which, while being more realistic than the PyPSA‑Eur default methods, does not fully model the German offshore grid in detail. Offshore wind technology costs include both, plant costs and the costs of connecting them to the onshore buses via power lines. These are aggregated into total installation costs.

Analogously to the preparation of the German data set, we update the marginal cost of gas-fired power plants also for the spatially aggregated European data set. As maximum additional installable capacities of gas-fired power plants in other European countries, we chose the same total number as for the German energy system, which corresponds to 336 GW.

Installed capacities and maximum installable capacities of battery storage systems and electrolyzers are not included in the PyPSA-Eur data set. For simplicity, we assume that battery storage systems as well as electrolyzers can be built at every onshore substation, and set an upper limit of 1,000 MW of installable capacity per substation.  In case of two busses of different voltage levels existing at the same substation, we assume that battery and electrolyzer capacities are always connected to the 380 kV bus. With the aforementioned total number of 634 substations, this leads to a maximum of 634 GW of battery and electrolyzer capacity to be installed in Germany. The energy-to-power ratio of batteries is assumed to be 2.

As maximum additional installable capacities of battery storage systems, and electrolyzers in other European countries, we chose the same total numbers as for the German energy system.

To achieve consistency between the  European zonal data set and our postprocessed German nodal data set, we aggregate all generation units, battery systems, and electrolyzers from the German data set and add these to the German transmission grid node in European data set. All assets are aggregated by technology as indicated in PyPSA's $carrier$ attribute. When building the capacity factor time series for the renewable generation units, capacity factors of single units are weighted based on their installed or maximum installable capacities. The German hydro storage units are not aggregated as technical parameters may be plant specific and the number German hydro storages is sufficiently low to not increase the size of the European zonal model substantially.

\subsection{Energy demand}\label{subsec:prep_energy_demand_data}
Electricity demand time series provided by PyPSA-Eur are based on historical data and therefore only reflect the historical electricity demand. These need to be adjusted when optimizing capacity expansion for future target years to account for increasing electricity demand caused by electrification. To do so, we upscale the demand time series at every electricity node proportionally to the difference of the total load, and the projected total load for our target year 2040. For load projections, we rely on the electricity demand time series from the TYNDP 2024 National Trends scenario 2040 (\cite{entsoe2024}).

Because this study focuses on the electricity sector, we do not model the hydrogen sector or hydrogen network expansion in detail. Nevertheless, we account for the electricity demand associated with hydrogen production. For this purpose, we use the electrolyzer operation profiles provided in the results of the TYNDP 2024 National Trends scenario and convert the resulting hydrogen production into hydrogen demand profiles. To correctly do so, we use the techno-economic assumptions from the TYNDP scenario when modeling electrolyzers. The treatment of these profiles in the European and German optimizations is described in \ref{appendix_two_step_method}. 

The electricity demand time series for the remaining European countries are also upscaled by load factors considering the total load increase from the PyPSA-Eur time series to the TYNDP results time series, as mentioned above.

\section{Two-step modeling approach}\label{appendix_two_step_method}

Based on the prepared input data, we first solve a spatially aggregated European capacity expansion problem. The European zonal model represents the transmission network at the bidding-zone level and neglects internal transmission constraints within bidding zones. It jointly determines technology capacities, hourly dispatch, and electricity exchanges between bidding zones from a European system-cost perspective. Because our analysis focuses on the German energy system, we introduce additional constraints to represent German policy targets and sector-specific assumptions. To account for the statutory expansion targets for renewable generation, we constrain the installed capacities within the German bidding zone. For the target year 2040, the prescribed capacities amount to 160~GW of onshore wind and 400~GW of solar photovoltaics (\cite{eeg2023}). Offshore wind targets are specified as 40~GW in 2035 and 70~GW in 2045. Linear interpolation between these milestones results in a target of 55~GW for 2040 (\cite{windseeg}).

As described in \ref{subsec:prep_energy_demand_data}, we derive hydrogen demand profiles from the electrolyzer operation time series of the TYNDP 2024 National Trends scenario. However, directly imposing the corresponding electrolyzer electricity demand would prescribe hydrogen production independently of the energy system conditions represented in our optimization. Inspection of the TYNDP profiles indicates substantial electrolyzer operation during periods of limited renewable availability. Applying these profiles exogenously could therefore increase the dispatch or expansion of thermal generation solely to satisfy inflexible electricity demand from electrolysis. To avoid this effect, we optimize electrolyzer dispatch within the European zonal model while preserving the annual zonal hydrogen demand. Electrolyzer operation is constrained to satisfy the prescribed hydrogen demand but can be shifted over time in response to energy system conditions. This allows hydrogen production to be aligned more closely with periods of high renewable availability and ensures greater consistency between electrolyzer operation and the capacity expansion decisions obtained from the European optimization. In the zonal and nodal optimization, we model a single hydrogen node per bidding zone, which is connected to all electricity nodes via electrolyzers. This reflects the assumption, that the hydrogen network within every country will be sufficiently expanded to transport hydrogen across large distances. Combined expansion optimization of the electricity and hydrogen network will be subject to future research.

The European optimization determines thermal generation, battery storage, and electrolyzer capacities in Germany, subject to the prescribed renewable capacity targets. It additionally provides hourly dispatch profiles and cross-border electricity exchanges between European bidding zones. Because capacities within Germany are available only at the bidding-zone level, they must be allocated to the buses of the German nodal model before the second optimization step.

Installed renewable generation capacities are allocated to German grid buses in proportion to their site-specific maximum installable capacities. Consequently, a larger share of the bidding-zone-level capacity is assigned to locations with greater technical potential, but sites with higher capacity factors are not prioritized. Spatially resolved estimates of maximum installable battery storage and electrolyzer capacities are not available in the PyPSA-eur dataset. In scenarios in which their siting is not optimized within the German nodal model, the capacities obtained from the European optimization are therefore distributed evenly across all eligible buses. At substations including buses of two voltage levels, we assume that battery storage and electrolyzer capacities are exclusively connected to the 380~kV bus. As a result, the German nodal model includes 634 batteries and electrolyzers, or depending on the scenario, 634 eligible buses for battery or electrolyzer siting or expansion.

The cross-border electricity exchanges of the German bidding zone obtained from the European optimization are transferred to the German nodal model as reference profiles. Where multiple interconnectors connect Germany with the same neighboring bidding zone, the aggregated exchange profile is distributed equally among the corresponding German border buses. Within the German nodal optimization, deviations from these reference profiles are permitted at a penalty. Specifically, the penalty is based on electricity generation by the domestic power plant with the highest marginal cost, accounting for the round-trip efficiency of battery storage. Given a maximum marginal generation cost of 175.17~EUR/MWh and a battery round-trip efficiency of 96\%, the resulting penalty is calculated as 
\begin{equation} 
    c^{\mathrm{cb}} = 1.1 \cdot \frac{175.17}{0.96} = 200.7~\text{EUR/MWh}. 
\end{equation} 
For simplicity, we use a penalty of 200~EUR/MWh. The optimization may reduce imports and exports but cannot increase their magnitude or reverse their direction.

To maintain feasibility of the German nodal model in all modeled scenarios, we additionally introduce feasibility slack variables in the nodal electricity balances and storage energy balances. These variables represent unserved electricity demand or surplus electricity that cannot be absorbed by the system. Their use is penalized at EUR~12,240/MWh, corresponding to the value of lost load for the German-Luxembourgish market zone reported by ACER (\cite{ACER2022}). Table \ref{tab:techno-economic-assumptions} provides an overview over all techno-economic assumptions. Capital cost have been calculated assuming a discount rate of 5\%.

Expansion of the German energy system is optimized for different expansion scenarios. These differ in the optimization of dispatch and capacities of battery storage systems and electrolyzers and are described in detail in Subsection ~\ref{subsec:method_german_model}. 

\begin{table}[H]
\centering
\caption{Techno-economic assumptions}
\label{tab:techno-economic-assumptions}
\begin{tabular}{lrl}
    \multicolumn{2}{l}{\textbf{Capital cost EUR/MW}} & \textbf{Source} \\
    \midrule
    Battery & 39,484.70 & PyPSA-eur \\
    Biomass & 294,201.05 & PyPSA-eur \\
    CCGT & 102,473.38 & PyPSA-eur \\
    Electrolyzer & 51,305.70 & TYNDP 2024 \\
    Geothermal & 0.00 & PyPSA-eur \\
    Hydro & 182,698.73 & PyPSA-eur \\
    OCGT & 46,485.66 & PyPSA-eur \\
    Offwind-AC & 195,021.02 & PyPSA-eur \\
    Offwind-DC & 221,627.41 & PyPSA-eur \\
    Onwind & 95,631.95 & PyPSA-eur \\
    PHS & 182,698.73 & PyPSA-eur \\
    RoR & 308,170.37 & PyPSA-eur \\
    Solar & 32,164.64 & PyPSA-eur \\
    Solar-HSAT & 38,226.72 & PyPSA-eur \\
    \multicolumn{2}{l}{\textbf{Capital cost EUR/km}} & \\
    \midrule
    AC Line 380 kV & 131,125.86 & NDP 2023 \\
    \multicolumn{2}{l}{\textbf{Capital cost EUR/MVA}} & \\
    \midrule
    Power Transformer 380/220 kV & 874.17 & NDP 2023 \\
    \multicolumn{2}{l}{\textbf{Marginal cost EUR/MW}} & \\
    \midrule
    CCGT & 97.11 & PyPSA-eur \\
    Biomass & 15.83 & PyPSA-eur \\
    Geothermal & 0.00 & PyPSA-eur \\
    Solar & 0.01 & PyPSA-eur \\
    Solar-HSAT & 0.01 & PyPSA-eur \\
    Offwind-AC & 0.01 & PyPSA-eur \\
    Onwind & 0.01 & PyPSA-eur \\
    RoR & 0.00 & PyPSA-eur \\
    Offwind-DC & 0.01 & PyPSA-eur \\
    Offwind-AC & 0.01 & PyPSA-eur \\
    \multicolumn{2}{l}{\textbf{Lifetime [a]}} & \\
    \midrule
    AC Line & 40 & NDP 2023\\
    Power transformer & 40 & NDP 2023\\
    Battery & 30 & PyPSA-eur \\
    CCGT & 30 & PyPSA-eur \\
    Electrolyzer & 25 & TYNDP 2024 \\
    Onwind & 30 & PyPSA-eur \\
    Offwind-AC & 30 & PyPSA-eur \\
    Offwind-DC & 30 & PyPSA-eur \\
    Solar & 40 & PyPSA-eur \\
    Solar-HSAT & 40 & PyPSA-eur \\
    \multicolumn{2}{l}{\textbf{Energy-to-power ratio}} & \\
    \midrule
    Battery & 2 & PyPSA-eur \\
    \multicolumn{2}{l}{\textbf{Efficiency}} & \\
    \midrule
    Battery & 0.96 & PyPSA-eur \\
    Electrolyzer & 0.71 & TYNDP 2024 \\
    \multicolumn{2}{l}{\textbf{Other}} & \\
    \midrule
    Value-of-Loss-Load & \multicolumn{1}{l}{12,440 EUR/MW} & TYNDP 2024 \\
    CO$_2$ & \multicolumn{1}{l}{147 EUR/tCO$_2$} & TYNDP 2024 \\
    Emission Factor CCGT & \multicolumn{1}{l}{0.2052 tCO$_2$/MWh} & TYNDP 2024 \\
\end{tabular}
\end{table}

\end{document}